\documentclass[aps,prd,reprint,superscriptaddress,preprintnumbers,longbibliography]{revtex4-1}

\usepackage{amsmath,amssymb,bm,mathrsfs,bbold,dsfont}
\usepackage{xfrac}
\usepackage[dvipsnames]{xcolor}
\usepackage{physics}
\usepackage{slashed}
\usepackage{multirow}
\usepackage{booktabs}

\usepackage{epsfig}
\usepackage{psfrag}
\usepackage{tikz}
\usepackage{tikz-feynman}
\usepackage{float}
\usepackage[caption=false]{subfig}  
\PassOptionsToPackage{caption=false}{subfig}

\usepackage[sort&compress]{natbib}
\usepackage[colorlinks=true,
    linkcolor=red,
    citecolor=blue,
    urlcolor=blue,
    filecolor=blue,
    anchorcolor=blue,
    menucolor=blue,
    linktocpage=true,
    pdfproducer=medialab,
    pdfa=true
]{hyperref}
\usepackage{cleveref}

\usepackage{setspace}
\usepackage{relsize}
\usepackage{enumerate}
\usepackage{comment}
\usepackage[normalem]{ulem}
\usepackage{srcltx}
\usepackage{xcolor}
\usepackage{diagbox}
\usepackage{appendix}

\newcommand{\fa}{f_a}
\newcommand{\ma}{m_a}
\newcommand{\Hinf}{H_{\rm inf}}

\newcommand{\dth}{\dot\theta}

\newcommand{\dinf}{\delta\theta_{\rm inf}}

\newcommand{\tmis}{\theta_{\rm mis}}

\begin{document}

\newcommand{\ourtitle}{Generic Constraints on Post-Inflationary Varying-Mass Solutions to Axion Isocurvature}

\title{\ourtitle}

\author{Junyi Cheng}
\email{junyi\_cheng@g.harvard.edu}
\affiliation{Department of Physics, Harvard University, Cambridge, MA 02138, USA
}
\author{Huangyu Xiao}
\email{huangyuxiao@fas.harvard.edu}

\affiliation{Department of Physics, Harvard University, Cambridge, MA 02138, USA
}
\affiliation{Physics Department, Boston University, Boston, MA 02215, USA
}

\begin{abstract}\noindent
Axion dark matter in pre-inflationary scenarios generally suffers from the so-called isocurvature problem: the axion is light during inflation and acquires an uncorrelated, nearly scale-invariant perturbation. Therefore, in the minimal setup, pre-inflationary axion dark matter, high-scale inflation and the observational bound on large-scale isocurvature cannot all hold at once. A varying axion mass generated after inflation can relax isocurvature constraints by damping the axion field displacement. We revisit this generic class of mechanisms by following the axion evolution with the varying potential. We find that the residual axion velocity can produce a substantial field displacement after the potential vanishes.  This severely constrains the amount of suppression one can obtain in these models.
We discuss the dependence on the mass-removal history and the additional constraints associated with the energy density of the sector generating the temporary potential. These effects can substantially restrict post-inflationary varying mass solutions to axion isocurvature and require a consistent treatment of the axion field, its velocity, and the cosmological background throughout the transition.
\end{abstract}
\maketitle

\section{Introduction}
The QCD axion, proposed as a dynamical solution to the strong CP problem \cite{Peccei:1977hh, Peccei:1977ur, Weinberg:1977ma, Wilczek:1977pj}, is also an ideal candidate for dark matter \cite{Preskill:1982cy, Abbott:1982af, Dine:1982ah}. Its mass is assumed to receive contributions only from the nonperturbative QCD potential, and the relic density can be produced from the standard vacuum misalignment mechanism, which naturally provides targets for ultralight dark matter searches. However, one also needs to explain why QCD contributions dominate over other contributions to the axion potential to fully solve the strong CP problem, which is known as the  ``axion quality problem'' \cite{Georgi:1981pu, Lazarides:1985bj, Casas:1987bw, Kamionkowski:1992mf, Holman:1992us, Barr:1992qq, Ghigna:1992iv}. This problem has motivated solutions that involve an accidental Peccei-Quinn (PQ) symmetry \cite{Barr:1992qq, Dine:1992vx, Randall:1992ut} or extra-dimension axions \cite{Witten:1984dg, Choi:2003wr, Conlon:2006tq, Svrcek:2006yi}. The axion cosmology can be categorized into two scenarios: pre-inflationary and post-inflationary scenarios, depending on whether there is a phase transition after inflation that spontaneously breaks the PQ symmetry. See \cite{Kawasaki:2013ae, Marsh:2015xka, Safdi:2022xkm, OHare:2024nmr, DiLuzio:2020wdo} for reviews. Extra-dimension axions are intrinsically in pre-inflationary scenarios \cite{Cicoli:2022fzy, Reece:2023czb, Benabou:2023npn, Reece:2025thc} because there is no 4d PQ symmetry to break after inflation, while other 4d models that solve the quality problem lead to a cosmological tension in the post-inflationary scenario \cite{Lu:2023ayc}. Therefore, the pre-inflationary scenario of axions might be preferred by UV theories.

A central challenge of the pre-inflationary axion as a dark matter candidate is the isocurvature perturbation on large scales \cite{Axenides:1983hj,Linde:1984ti,Linde:1985yf,Seckel:1985tj,Lyth:1989pb}. In such a scenario, a light axion acquires angular fluctuations during inflation with a characteristic amplitude
\begin{equation}
  \delta\theta_{\rm inf}\simeq\frac{H_{\rm inf}}{2\pi f_a},
  \label{eq:inflation}
\end{equation}
where $H_{\rm inf}$ is the inflationary Hubble rate and $f_a$ is the axion
decay constant. These fluctuations become axion density isocurvature when
the QCD potential generates the axion mass, with an amplitude $A_{\rm iso}\approx (2\delta\theta_{\rm inf}/\bar{\theta})^2$. For a Hubble scale comparable to the axion decay constant, the isocurvature perturbation is order one. However, the isocurvature perturbation is constrained to be extremely small, $A_{\rm iso}<0.038 A_s\approx 7.98\times 10^{-11}$, which highly restricts inflation scale in the
pre-inflationary axion dark-matter scenario~\cite{Planck:2018jri}.

Many mechanisms have been proposed to relax the tension regarding large scale axion isocurvature (see \cite{Chakraborty:2025lyp,Verner:2026cbn} for classifications): enhancing the axion mass during inflation \cite{Jeong:2013xta,Takahashi:2015waa,Co:2018mho,Co:2018phi,Kitano:2021fdl,Koutsangelas:2022lte,Kitano:2023mra,Wada:2024txn,Freese:2026xax,Sfakianakis:2026rge,Dine:2004cq,Dine:2014gba,Higaki:2014ooa,Kawasaki:2015lea,Berbig:2024ufe,Chakraborty:2025lyp}, modifying post-inflationary axion dynamics through additional potential terms \cite{Kawasaki:2015lpf,Nomura:2015xil,Houston:2017kwe,Kawasaki:2017xwt,Kitajima:2020kig,Banerjee:2024ykz,Higaki:2016yqk,Jeong:2022kdr} (which this paper is going to focus on), enhancing the effective axion decay constant or angular kinetic normalization during inflation \cite{Linde:1991km,Kawasaki:1995ta,Kasuya:1996ns,Kasuya:1997td,Kawasaki:2013iha,Choi:2014uaa,Chun:2014xva,Harigaya:2015hha,Kawasaki:2017kkr,Kawasaki:2018qwp,Kozow:2022whq,Graham:2025iwx,Lyu:2026rwo,Kasuya:2009up,Tadepalli:2026mdc,Folkerts:2013tua,Fairbairn:2014zta,Belokon:2022pqf,Rigouzzo:2025ycb,DeAngelis:2026suo,McDonald:2026pbf,Nakayama:2015pba,Ibe:2019yew,Nakagawa:2025suc,Choi:2026tup}, a combination of these approaches or their combination with entropy dilution \cite{Kearney:2016vqw,Kawasaki:2026jen,Choi:2015zra,Kawasaki:2008jc}, and changing the abundance or the perturbation transfer \cite{Kawasaki:2015pva,Kitajima:2014xla,Agrawal:2017eqm,Choi:2022nlt}.
In some mechanisms that modify the post-inflationary axion dynamics while the PQ symmetry remains broken, the isocurvature bound is relaxed through a reduced axion fraction or a larger initial angle compatible with the final dark matter abundance, while the fractional axion perturbation is not suppressed \cite{Kawasaki:2015lpf,Kawasaki:2017xwt,Banerjee:2024ykz}.
The viability of these mechanisms is model dependent; for critiques of some specific realizations, see \cite{Choi:1996fs,Kobayashi:2016qld,Kitajima:2017peg,Ballesteros:2021bee,DalCin:2023uai,Rigouzzo:2025hza}.

Among these solutions, one generic class to reduce the primordial isocurvature fluctuation is to make the axion
temporarily heavy after inflation and before the QCD potential starts to dominate \cite{Nomura:2015xil,Kawasaki:2017xwt,Banerjee:2024ykz}. The field then oscillates around the temporary minimum and its oscillation amplitude decreases. The additional potential
subsequently disappears, leaving the ordinary QCD potential to govern
the late-time dynamics. Hidden magnetic monopoles provide a concrete
setting for a temporary mass through the Witten effect, with confinement
and annihilation providing a mechanism to remove the early mass term \cite{Kawasaki:2015lpf,Nomura:2015xil,Kawasaki:2017xwt,Banerjee:2024ykz,Higaki:2016yqk}. Since the minimum of the early potential is not aligned with the minimum of the QCD potential, this naturally reproduces the standard misalignment mechanism, provided that the initial isocurvature has been damped enough.
There are also other models providing a time-varying mass with hidden sector strong dynamics or new PQ breaking terms \cite{Kitajima:2014xla,Choi:2015zra,Co:2018phi,Jeong:2022kdr}.
In this study, we will show that the time variation of the temporary potential is an essential part of this
history, which has not been treated carefully in the previous literature. A decreasing oscillation amplitude does not imply that the field is resting at its minimum. When $m_a\gg H$, the field repeatedly passes
through the potential well with a velocity of order $m_a A$, where $A$ is its
oscillation amplitude. Removing the early potential preserves that
velocity in a sudden transition, and the subsequent axion field evolution can even
produce a displacement much larger than the undamped field amplitude. We will also show that the parameter space that can solve the isocurvature problem is still narrow even if one can realize a model with a gradually varying axion mass.

\section{The varying mass solution}
Now we introduce the basic mechanism of the varying-mass solution to the axion isocurvature problem. Suppose the initial inflationary isocurvature perturbation is $\ \delta\theta_{i}\simeq \mathcal{O}(1)$, the temporary potential, which is turned on after inflation but before the QCD era, will damp the initial axion isocurvature. The axion potential can be schematically expressed as
\begin{equation}
    V_\theta(T)=V_E(T,\theta-\theta_{\rm mis})+V_{\rm QCD}(T,\theta),
\end{equation}
where $V_E(T)$ is the early axion potential minimized at $\theta=\theta_{\rm mis}$. The early potential turns on at $T=T_i$ and turns off at $T=T_f$. The second term is the axion potential contributed by QCD, minimized exactly at $\theta=0$. Note that the QCD potential is suppressed at temperatures much higher than the QCD confinement scale. Also, the early potential is much larger than $\Lambda_{\rm QCD}^4$ so the heavy axion mass at early time can damp the axion field significantly before the QCD potential takes over.
When the axion field starts to roll over the potential $V_E$, the corresponding induced axion mass satisfies $m_{E}(R_i)= 3 H$, where $R_i$ is the scale factor at this critical time. During the damping phase, the quadratic term of the axion potential will dominate; thus the axion number is conserved:
\begin{equation}
N \equiv \tfrac12\, R^3 \ma A^2 = {\rm const},
\label{eq:number}
\end{equation}
which implies a decreasing amplitude over time:
\begin{equation}
    A \propto \big(R^3\ma\big)^{-1/2}.
\end{equation}
The field inhomogeneity during the damping phase is described by
\begin{equation}
    \delta \theta_f =D_0\delta \theta_i \approx \delta \theta_i \left(\frac{R_f} {R_i}\right)^{-3/2} \left(\frac{m_E(R_f)}{m_E(R_i)}\right)^{-1/2},
\end{equation}
where $D_0$ is the damping factor during the era of the early axion potential. Note that this expression is independent of the cosmological epoch. If the early potential is present for an extended period, then both $\delta\theta_f$ and $\theta_f$ approach zero, since the axion field will tend to universally evolve to the minimum of the potential independent of its initial condition. The minimum of $V_E$ is generally misaligned with the minimum of the QCD potential when they originate from different physics. Therefore, the axion field acquires a nearly homogeneous misalignment angle $\theta_{\rm mis}$ after the QCD phase transition, reproducing the standard misalignment mechanism.

The axion mass induced by a population of magnetic monopoles via Witten's effect is a concrete example to realize this scenario, as considered in \cite{Nomura:2015xil}. 
In such scenarios,
the temporary mass comes from a diluting density of hidden monopoles, whose density depends on the axion field. The induced axion potential is
\begin{equation}
    V_E(T)=m_E^2f_a^2= n_M m_M(\theta),
\end{equation}
where $n_M$ is the monopole number density and $M_M(\theta)$ is the axion-field-dependent monopole/dyon mass \cite{Bagherian:2026jxz}. Therefore, the induced axion mass scales as
$m_E^2\propto n_M\propto R^{-3}$. Subsequently, the axion field is damping with $A\propto\bigl(R^{3}m_E\bigr)^{-1/2}\propto R^{-3/4}$. For a benchmark, we consider an induced axion mass that starts with $m_E=3H$ at $T_i\simeq10^{11}$ GeV, and the monopoles annihilate away at $T_f\simeq 10^{4}$ GeV through Higgsing the dark $U(1)$ magnetic field,
so the damping factor is
\begin{equation}\label{eq:damping_factor}
D_0=\Bigl(\frac{R_f}{R_i}\Bigr)^{-\frac32}\Bigl(\frac{m_E(R_f)}{m_E(R_i)}\Bigr)^{-\frac12}=\Bigl(\frac{T_f}{T_i}\Bigr)^{\frac34}\simeq5\times10^{-6}.
\end{equation}
The Planck bound on the isocurvature
\begin{equation}
\label{eq:Planck}
\frac{\Omega_a}{\Omega_{\rm DM}}\,\frac{\delta\theta_f}{\theta_{\rm mis}}=\frac{\Omega_a}{\Omega_{\rm DM}}\,\frac{D_0\delta\theta_i}{\theta_{\rm mis}}\lesssim 5\times10^{-6}
\end{equation}
requires $D_0\lesssim 10^{-5}$ for order-one isocurvature perturbations and misalignment angle. The model therefore appears sufficient at this level of estimate. As we will show later, the above estimate missed an important axion field enhancement introduced by the disappearing phase of the early axion potential, which will place stringent constraints on these models.

\section{Axion Kicks with Varying Potential}
In this section, we study the dynamical effect of the disappearing mass term. In particular, we identify a kick factor that the previous literature has ignored during the disappearance of this early mass term. We show that this kick factor is always there no matter whether this early mass term is turned off gradually or suddenly. Suppose the early potential terminated at $t_f$, with an amplitude
$A_f$. During the termination, the axion mass changes from $m_f$ to a value below the Hubble scale at $t_f$ with a rate higher than the axion oscillation frequency.
At that moment, the axion field coherently carries velocity $\dth_f \simeq m_f A_f$ and will continue to roll for about a Hubble time, which generates a kick on the zero-mode axion field:
\begin{equation}
\delta\theta_0 = K A_f \simeq \frac{\dth_f}{H_f} = \frac{m_f}{H_f}\,A_f,
\label{eq:coast}
\end{equation}
where $K=m_f/H_f$ is the kick factor in a sudden removal scenario, which is expected in most physical mechanisms that involve phase transitions or other rapid processes.  Take the monopole-induced axion mass scenario as an example, $m_E\propto R^{-3/2}$, and the actual axion field value after accounting for the kick factor will be
\begin{equation}
   \delta\theta_f=\delta\theta_iD_0 K= \delta\theta_i\Bigl(\frac{T_f}{T_i}\Bigr)^{1/4}.
\end{equation}
Therefore, the final suppression on the initial isocurvature perturbation is not as significant as the previously considered damping-only factor in \eqref{eq:damping_factor}. Taking the same benchmark with $T_i=10^{11}$ GeV and $T_f=10^4$ GeV, the suppression factor is only about $0.02$, which cannot solve the isocurvature problem. Even if we propose something extreme, with $T_i=10^{15}$ GeV and $T_f= 1$ MeV, the suppression factor is still one order of magnitude off if we start with initially order-one isocurvature perturbations.

Even if the mass term is removed gradually, there is still a large kick factor on the field amplitude.
In such scenarios, since the axion number is still conserved, ignoring the expansion of the universe, the axion amplitude varies as $A\propto m_a^{-1/2}$. Axions will continue to behave as nonrelativistic matter until the mass falls below Hubble, which indicates a kick factor of
\begin{equation}
K= \left(\frac{m_f}{H_f}\right)^{1/2}.
\label{eq:master}
\end{equation}
The final axion field value can be expressed as
\begin{equation}
\label{eq:K_adia}
{\delta\theta_{\rm final}}
\;=A_i\,\left(\frac{m_i}{H_i}\,\frac{T_f}{T_i}\right)^{1/2}.
\end{equation}
The cosmological epoch enters \eqref{eq:coast} and \eqref{eq:K_adia} only through the values of $T_i$, $T_f$, $m_f$ and $H_f$; the expressions themselves hold in any epoch. Even in the gradual turn-off scenario, $m_f=H_f$, the suppression factor here is smaller than that in the previous literature \cite{Kawasaki:2015lpf,Nomura:2015xil,Kawasaki:2017xwt,Banerjee:2024ykz}. The above statement does not depend on the temperature dependence of the early axion mass term. However, the temperature dependence does determine how extended the damping phase can be.
Suppose that $m_E\propto T^{n/2}$. For $n\leq4$ and a radiation-dominated universe, we have
\begin{equation}
\frac{m_f}{H_f}=\frac{m_i}{H_i}\Bigl(\frac{T_i}{T_f}\Bigr)^{\frac{4-n}{2}}\ge\frac{m_i}{H_i}>1.
\end{equation}
Therefore, the damping phase can last as long as the early potential is not turned off. In such scenarios,
$K>1$ no matter how the mass is removed. Thus, the kick $K$ from mass removal amplifies $\delta\theta$ and partly cancels the suppression $D_0$ from the massive period.

For $n>4$ the mass falls faster than Hubble and drops below it by itself, at $T_f$ defined by $m_E(T_f)=H_f$, with nothing to remove. There is therefore no kick (i.e., $K=1$), and the surviving fluctuation $\delta\theta_f=D_0\,\delta\theta_i$ is damping alone. The price is that $T_f$ is no longer a free parameter. It is fixed by
\begin{gather}
\frac{T_f}{T_i}=\Bigl(\frac{H_i}{m_i}\Bigr)^{\frac{2}{n-4}},\\
D_0=\Bigl(\frac{T_f}{T_i}\Bigr)^{\frac{6-n}{4}}=\Bigl(\frac{m_i}{H_i}\Bigr)^{-\frac{6-n}{2(n-4)}},
\end{gather}
so the only hierarchy available is $m_i/H_i$. For $n\ge6$ the amplitude does not decrease at all during the massive epoch, and this solution becomes invalid. Therefore, even if one attempts to remove the kick factor by using a quickly decaying potential for $4<n<6$, the damping phase is still too short to have meaningfully suppressed isocurvature.

The axion kick is not a problem for the other class of solutions with the heavy axion period $m_E\gtrsim H$ during inflation instead of during radiation domination, because $D_0$ and $K$ are no longer controlled by the same hierarchy. Suppose $m_E\propto R^{-n/2}$ (where $n$ is determined by the inflation physics, and it is reasonable to expect $n\approx0$ given that the inflaton is in slow-roll) with $T\propto R^{-1}$ for cold inflation and the massive period lasts $N$ e-folds, then
\begin{equation}
\frac{m_f}{H_f}=\frac{m_i}{H_i}\,e^{-nN/2},
\end{equation}
i.e., the mass can self-terminate (kick-free) for $n>0$ instead of $n>4$. Even if the mass is removed by hand (for $n\geq0$), the damping factor
\begin{equation}
D_0=\Bigl(\frac{R_f}{R_i}\Bigr)^{-\frac32}\Bigl(\frac{m_f}{m_i}\Bigr)^{-\frac12}=e^{-\frac{6-n}{4}N}
\end{equation}
falls exponentially with $N$ while the kick factor
\begin{equation}
K=\Bigl(\frac{m_f}{H_f}\Bigr)^{q}=\Bigl(\frac{m_i}{H_i}\Bigr)^{q}e^{-\frac{nq}{2}N}
\end{equation}
is bounded by $(m_i/H_i)^q$, with $q=1$ for sudden transition and $q=1/2$ for gradual mass removal. Therefore, the kick cannot undo the exponential damping.

\section{Constraints on realistic models}
Now we apply our previous results to realistic models to determine what is required to realize a favored isocurvature suppression consistent with observations. The isocurvature bound requires the damping factor multiplied by the kick factor to satisfy:
\begin{align}
D_0K\lesssim&4.5\times10^{-6}\,\frac{\Omega_{\rm DM}}{\Omega_a}\,\frac{\tmis}{\dinf}\\
=&2.8\times10^{-6}\,\frac{\Omega_{\rm DM}}{\Omega_a}\,
\frac{\fa\tmis}{10^{12}\,{\rm GeV}}\,
\frac{10^{13}\,{\rm GeV}}{\Hinf}.
\label{eq:Sreq}
\end{align}
The best-case scenario is a gradually varying axion potential that turns off the axion mass. However, this is not the case for realistic models. One needs to get rid of the monopole abundance that induces the axion potential; otherwise, the hidden monopoles will dominate the universe. The mechanism to achieve this is Higgsing the dark $U(1)$ field so that hidden monopoles will be connected by strings and annihilate with each other. The annihilation rate driven by the string tension is much higher than the axion oscillation rate. As a conservative estimate, we consider the timescale that the strings need to pull monopole pairs together after Higgsing. The monopoles will have a typical separation of $l_M\sim n_M^{-1/3}$ and the string tension is $\mu=v_s^2$, where $v_s$ is the symmetry-breaking scale as well as the temperature of Higgsing the dark $U(1)$. We obtain the comparison between the pulling time and axion frequency as
\begin{equation}
\begin{aligned}
m_s \tau_{\rm pull} \simeq{}&
3.2 \times 10^{-5}
\left(\frac{v_M}{10^{11}\,{\rm GeV}}\right)^{2/3}
\\
&\times
\left(\frac{T_i}{10^{11}\,{\rm GeV}}\right)^{1/3}
\left(\frac{f_a}{10^{12}\,{\rm GeV}}\right)^{-1/3}.
\end{aligned}
\end{equation}
Therefore, the benchmark values of the monopole model that would have solved the axion isocurvature problem feature a sudden mass removal process. In such scenarios, the maximum suppression one can obtain is $(T_f/T_i)^{1/4}$ for $n=3$,  which is not enough to solve the isocurvature problem even under the most aggressive assumptions.

Supposing one can realize a less sudden potential change with other models, the most optimistic scenario for suppressing the isocurvature perturbations is a slowly varying axion potential that removes the axion mass such that the axion number is conserved. We will study the generic constraints on these models.
Consider a temperature dependent mass $m_E^2\propto T^{n}$, the damping and the kick factor combine into
\begin{equation}
D_0K=\Bigl(\frac{T_f}{T_i}\Bigr)^{\frac{6-n}{4}}
\Bigl(\frac{m_i}{H_i}\Bigr)^{\frac12}\Bigl(\frac{T_i}{T_f}\Bigr)^{\frac{4-n}{4}}
=\Bigl(\frac{m_i}{H_i}\Bigr)^{\frac12}\Bigl(\frac{T_f}{T_i}\Bigr)^{\frac12},
\label{eq:DKgeneral}
\end{equation}
independent of $n$. Since $m_i\sim H_i$, we have established the final field value as a function of $T_f/T_i$, which is insensitive to the exact evolution of the axion mass during the damping phase. Now we ask the following question: what is the largest allowed ratio of $T_f/T_i$? One constraint comes from observations. Since the inflation scale has an upper bound, this limits the reheating temperature, and thus $T_i\simeq10^{15}$ GeV since the damping phase starts after inflation. We also need to finish the damping phase before the QCD axion potential turns on; otherwise, the standard vacuum misalignment is modified, which gives $T_f\simeq1$ GeV. However, there are more stringent bounds once we consider the actual energy component of the theory that induces a varying axion potential. Take the monopole-induced mass as an example again, the monopole will start with a energy density to provide the axion with a large mass, which is \cite{Bagherian:2026jxz}
\begin{equation}
    m_E^2f_a^2 = \frac{\alpha_D^2}{4\pi^2}\rho_M,
\end{equation}
where $m_E(T_i)=3H_i$. Eventually, we will reach monopole domination since the radiation density scales down faster than the matter density. This happens at
\begin{equation}
    \frac{T_f}{T_i}= \frac{96\pi^3}{\alpha_D^2}\frac{f_a^2}{M_{\rm pl}^2},
\end{equation}
and thus the maximum damping before monopole domination is
\begin{equation}
D_0K\Big|_{\rm max}\simeq     \sqrt{3}\left(\frac{T_f}{T_i}\right)^{1/2}
    \simeq 7.7\times10^{-5}
    \left(\frac{f_a}{10^{12}\,\mathrm{GeV}}\right)
    \left(\frac{\alpha_D}{0.1}\right)^{-1}.
\label{eq:Sideal}
\end{equation}
One may lower the axion decay constant $f_a$ to reach a more suppressed isocurvature. However, $f_a\sim 10^{12}$ GeV is motivated by the axion relic abundance in the vacuum misalignment mechanism. Fine-tuning the misalignment angle can lead to an even larger $f_a$ to produce the same dark matter density. The axion field can continue to damp even in a monopole-dominated universe, but would require additional model building for the hidden sector monopoles to decay back into Standard Model plasma and avoid the $N_{\rm eff}$ bound. This is not a no-go theorem, but rather presents the model-building challenges for post-inflationary varying mass solutions to solve the axion isocurvature problem. One would need some mechanism to gradually vary the axion mass. Additionally, if the induced axion mass is related to some matter density, one would eventually reach early matter domination. Then the generic constraint is that one needs to couple the dark sector to the Standard Model so it can reheat to visible particles. On the other hand, early matter domination can provide signatures such as enhanced dark matter substructures \cite{Erickcek:2011us,Barenboim:2013gya,Fan:2014zua,Nelson:2018via,Visinelli:2018wza,Blinov:2019jqc,Hardy:2026mkp,Angulo:2026xjc}, which can be a detectable signal for this generic class of models.

\section{Discussion}
We point out that the disappearance of a temporary axion mass can produce a parametrically large kick, placing stringent constraints on post-inflationary varying-mass solutions to the axion isocurvature problem.  As a result, a varying potential that involves sudden changes in axion masses cannot suppress an order-one initial isocurvature perturbation to an extent that remains consistent with observational constraints.
Even in the most optimistic scenario where the axion potential varies gradually, the energy density of the sector generating the temporary potential can limit the duration of damping. In monopole realizations, extending this period may lead to early matter domination, requiring a consistent treatment of monopole annihilation and reheating. These constraints do not constitute a general no-go theorem, but impose additional requirements on viable models. Exploring explicit realizations that satisfy these requirements while reproducing the observed dark matter abundance remains an important direction for future work.

\section*{Acknowledgments}

We thank Huy Tran, Lisa Randall, Marius Kongsore, Wayne Hu, and Kevin Langhoff for helpful discussions. We especially thank Matthew Reece for the discussions and comments on the draft.
JC is supported in part by the DOE Grant DE-SC0013607.
HX is supported by the DOE Grant DE-SC0026297. 
\bibliography{ref}

\begin{thebibliography}{109}%
\makeatletter
\providecommand \@ifxundefined [1]{%
 \@ifx{#1\undefined}
}%
\providecommand \@ifnum [1]{%
 \ifnum #1\expandafter \@firstoftwo
 \else \expandafter \@secondoftwo
 \fi
}%
\providecommand \@ifx [1]{%
 \ifx #1\expandafter \@firstoftwo
 \else \expandafter \@secondoftwo
 \fi
}%
\providecommand \natexlab [1]{#1}%
\providecommand \enquote  [1]{``#1''}%
\providecommand \bibnamefont  [1]{#1}%
\providecommand \bibfnamefont [1]{#1}%
\providecommand \citenamefont [1]{#1}%
\providecommand \href@noop [0]{\@secondoftwo}%
\providecommand \href [0]{\begingroup \@sanitize@url \@href}%
\providecommand \@href[1]{\@@startlink{#1}\@@href}%
\providecommand \@@href[1]{\endgroup#1\@@endlink}%
\providecommand \@sanitize@url [0]{\catcode `\\12\catcode `\$12\catcode `\&12\catcode `\#12\catcode `\^12\catcode `\_12\catcode `\%12\relax}%
\providecommand \@@startlink[1]{}%
\providecommand \@@endlink[0]{}%
\providecommand \url  [0]{\begingroup\@sanitize@url \@url }%
\providecommand \@url [1]{\endgroup\@href {#1}{\urlprefix }}%
\providecommand \urlprefix  [0]{URL }%
\providecommand \Eprint [0]{\href }%
\providecommand \doibase [0]{http://dx.doi.org/}%
\providecommand \selectlanguage [0]{\@gobble}%
\providecommand \bibinfo  [0]{\@secondoftwo}%
\providecommand \bibfield  [0]{\@secondoftwo}%
\providecommand \translation [1]{[#1]}%
\providecommand \BibitemOpen [0]{}%
\providecommand \bibitemStop [0]{}%
\providecommand \bibitemNoStop [0]{.\EOS\space}%
\providecommand \EOS [0]{\spacefactor3000\relax}%
\providecommand \BibitemShut  [1]{\csname bibitem#1\endcsname}%
\let\auto@bib@innerbib\@empty
\bibitem [{\citenamefont {Peccei}\ and\ \citenamefont {Quinn}(1977{\natexlab{a}})}]{Peccei:1977hh}%
  \BibitemOpen
  \bibfield  {author} {\bibinfo {author} {\bibfnamefont {R.~D.}\ \bibnamefont {Peccei}}\ and\ \bibinfo {author} {\bibfnamefont {Helen~R.}\ \bibnamefont {Quinn}},\ }\bibfield  {title} {\enquote {\bibinfo {title} {{CP Conservation in the Presence of Instantons}},}\ }\href {\doibase 10.1103/PhysRevLett.38.1440} {\bibfield  {journal} {\bibinfo  {journal} {Phys. Rev. Lett.}\ }\textbf {\bibinfo {volume} {38}},\ \bibinfo {pages} {1440--1443} (\bibinfo {year} {1977}{\natexlab{a}})}\BibitemShut {NoStop}%
\bibitem [{\citenamefont {Peccei}\ and\ \citenamefont {Quinn}(1977{\natexlab{b}})}]{Peccei:1977ur}%
  \BibitemOpen
  \bibfield  {author} {\bibinfo {author} {\bibfnamefont {R.~D.}\ \bibnamefont {Peccei}}\ and\ \bibinfo {author} {\bibfnamefont {Helen~R.}\ \bibnamefont {Quinn}},\ }\bibfield  {title} {\enquote {\bibinfo {title} {{Constraints Imposed by CP Conservation in the Presence of Instantons}},}\ }\href {\doibase 10.1103/PhysRevD.16.1791} {\bibfield  {journal} {\bibinfo  {journal} {Phys. Rev. D}\ }\textbf {\bibinfo {volume} {16}},\ \bibinfo {pages} {1791--1797} (\bibinfo {year} {1977}{\natexlab{b}})}\BibitemShut {NoStop}%
\bibitem [{\citenamefont {Weinberg}(1978)}]{Weinberg:1977ma}%
  \BibitemOpen
  \bibfield  {author} {\bibinfo {author} {\bibfnamefont {Steven}\ \bibnamefont {Weinberg}},\ }\bibfield  {title} {\enquote {\bibinfo {title} {{A New Light Boson?}}}\ }\href {\doibase 10.1103/PhysRevLett.40.223} {\bibfield  {journal} {\bibinfo  {journal} {Phys. Rev. Lett.}\ }\textbf {\bibinfo {volume} {40}},\ \bibinfo {pages} {223--226} (\bibinfo {year} {1978})}\BibitemShut {NoStop}%
\bibitem [{\citenamefont {Wilczek}(1978)}]{Wilczek:1977pj}%
  \BibitemOpen
  \bibfield  {author} {\bibinfo {author} {\bibfnamefont {Frank}\ \bibnamefont {Wilczek}},\ }\bibfield  {title} {\enquote {\bibinfo {title} {{Problem of Strong $P$ and $T$ Invariance in the Presence of Instantons}},}\ }\href {\doibase 10.1103/PhysRevLett.40.279} {\bibfield  {journal} {\bibinfo  {journal} {Phys. Rev. Lett.}\ }\textbf {\bibinfo {volume} {40}},\ \bibinfo {pages} {279--282} (\bibinfo {year} {1978})}\BibitemShut {NoStop}%
\bibitem [{\citenamefont {Preskill}\ \emph {et~al.}(1983)\citenamefont {Preskill}, \citenamefont {Wise},\ and\ \citenamefont {Wilczek}}]{Preskill:1982cy}%
  \BibitemOpen
  \bibfield  {author} {\bibinfo {author} {\bibfnamefont {John}\ \bibnamefont {Preskill}}, \bibinfo {author} {\bibfnamefont {Mark~B.}\ \bibnamefont {Wise}}, \ and\ \bibinfo {author} {\bibfnamefont {Frank}\ \bibnamefont {Wilczek}},\ }\bibfield  {title} {\enquote {\bibinfo {title} {{Cosmology of the Invisible Axion}},}\ }\href {\doibase 10.1016/0370-2693(83)90637-8} {\bibfield  {journal} {\bibinfo  {journal} {Phys. Lett. B}\ }\textbf {\bibinfo {volume} {120}},\ \bibinfo {pages} {127--132} (\bibinfo {year} {1983})}\BibitemShut {NoStop}%
\bibitem [{\citenamefont {Abbott}\ and\ \citenamefont {Sikivie}(1983)}]{Abbott:1982af}%
  \BibitemOpen
  \bibfield  {author} {\bibinfo {author} {\bibfnamefont {L.~F.}\ \bibnamefont {Abbott}}\ and\ \bibinfo {author} {\bibfnamefont {P.}~\bibnamefont {Sikivie}},\ }\bibfield  {title} {\enquote {\bibinfo {title} {{A Cosmological Bound on the Invisible Axion}},}\ }\href {\doibase 10.1016/0370-2693(83)90638-X} {\bibfield  {journal} {\bibinfo  {journal} {Phys. Lett. B}\ }\textbf {\bibinfo {volume} {120}},\ \bibinfo {pages} {133--136} (\bibinfo {year} {1983})}\BibitemShut {NoStop}%
\bibitem [{\citenamefont {Dine}\ and\ \citenamefont {Fischler}(1983)}]{Dine:1982ah}%
  \BibitemOpen
  \bibfield  {author} {\bibinfo {author} {\bibfnamefont {Michael}\ \bibnamefont {Dine}}\ and\ \bibinfo {author} {\bibfnamefont {Willy}\ \bibnamefont {Fischler}},\ }\bibfield  {title} {\enquote {\bibinfo {title} {{The Not So Harmless Axion}},}\ }\href {\doibase 10.1016/0370-2693(83)90639-1} {\bibfield  {journal} {\bibinfo  {journal} {Phys. Lett. B}\ }\textbf {\bibinfo {volume} {120}},\ \bibinfo {pages} {137--141} (\bibinfo {year} {1983})}\BibitemShut {NoStop}%
\bibitem [{\citenamefont {Georgi}\ \emph {et~al.}(1981)\citenamefont {Georgi}, \citenamefont {Hall},\ and\ \citenamefont {Wise}}]{Georgi:1981pu}%
  \BibitemOpen
  \bibfield  {author} {\bibinfo {author} {\bibfnamefont {Howard~M.}\ \bibnamefont {Georgi}}, \bibinfo {author} {\bibfnamefont {Lawrence~J.}\ \bibnamefont {Hall}}, \ and\ \bibinfo {author} {\bibfnamefont {Mark~B.}\ \bibnamefont {Wise}},\ }\bibfield  {title} {\enquote {\bibinfo {title} {{Grand Unified Models With an Automatic {Peccei-Quinn} Symmetry}},}\ }\href {\doibase 10.1016/0550-3213(81)90433-8} {\bibfield  {journal} {\bibinfo  {journal} {Nucl. Phys. B}\ }\textbf {\bibinfo {volume} {192}},\ \bibinfo {pages} {409--416} (\bibinfo {year} {1981})}\BibitemShut {NoStop}%
\bibitem [{\citenamefont {Lazarides}\ \emph {et~al.}(1986)\citenamefont {Lazarides}, \citenamefont {Panagiotakopoulos},\ and\ \citenamefont {Shafi}}]{Lazarides:1985bj}%
  \BibitemOpen
  \bibfield  {author} {\bibinfo {author} {\bibfnamefont {George}\ \bibnamefont {Lazarides}}, \bibinfo {author} {\bibfnamefont {C.}~\bibnamefont {Panagiotakopoulos}}, \ and\ \bibinfo {author} {\bibfnamefont {Q.}~\bibnamefont {Shafi}},\ }\bibfield  {title} {\enquote {\bibinfo {title} {{Phenomenology and Cosmology With Superstrings}},}\ }\href {\doibase 10.1103/PhysRevLett.56.432} {\bibfield  {journal} {\bibinfo  {journal} {Phys. Rev. Lett.}\ }\textbf {\bibinfo {volume} {56}},\ \bibinfo {pages} {432} (\bibinfo {year} {1986})}\BibitemShut {NoStop}%
\bibitem [{\citenamefont {Casas}\ and\ \citenamefont {Ross}(1987)}]{Casas:1987bw}%
  \BibitemOpen
  \bibfield  {author} {\bibinfo {author} {\bibfnamefont {J.~A.}\ \bibnamefont {Casas}}\ and\ \bibinfo {author} {\bibfnamefont {Graham~G.}\ \bibnamefont {Ross}},\ }\bibfield  {title} {\enquote {\bibinfo {title} {{A Solution to the Strong {CP} Problem in Superstring Models}},}\ }\href {\doibase 10.1016/0370-2693(87)91152-X} {\bibfield  {journal} {\bibinfo  {journal} {Phys. Lett. B}\ }\textbf {\bibinfo {volume} {192}},\ \bibinfo {pages} {119--124} (\bibinfo {year} {1987})}\BibitemShut {NoStop}%
\bibitem [{\citenamefont {Kamionkowski}\ and\ \citenamefont {March-Russell}(1992)}]{Kamionkowski:1992mf}%
  \BibitemOpen
  \bibfield  {author} {\bibinfo {author} {\bibfnamefont {Marc}\ \bibnamefont {Kamionkowski}}\ and\ \bibinfo {author} {\bibfnamefont {John}\ \bibnamefont {March-Russell}},\ }\bibfield  {title} {\enquote {\bibinfo {title} {{Planck scale physics and the Peccei-Quinn mechanism}},}\ }\href {\doibase 10.1016/0370-2693(92)90492-M} {\bibfield  {journal} {\bibinfo  {journal} {Phys. Lett. B}\ }\textbf {\bibinfo {volume} {282}},\ \bibinfo {pages} {137--141} (\bibinfo {year} {1992})},\ \Eprint {http://arxiv.org/abs/hep-th/9202003} {arXiv:hep-th/9202003} \BibitemShut {NoStop}%
\bibitem [{\citenamefont {Holman}\ \emph {et~al.}(1992)\citenamefont {Holman}, \citenamefont {Hsu}, \citenamefont {Kephart}, \citenamefont {Kolb}, \citenamefont {Watkins},\ and\ \citenamefont {Widrow}}]{Holman:1992us}%
  \BibitemOpen
  \bibfield  {author} {\bibinfo {author} {\bibfnamefont {Richard}\ \bibnamefont {Holman}}, \bibinfo {author} {\bibfnamefont {Stephen D.~H.}\ \bibnamefont {Hsu}}, \bibinfo {author} {\bibfnamefont {Thomas~W.}\ \bibnamefont {Kephart}}, \bibinfo {author} {\bibfnamefont {Edward~W.}\ \bibnamefont {Kolb}}, \bibinfo {author} {\bibfnamefont {Richard}\ \bibnamefont {Watkins}}, \ and\ \bibinfo {author} {\bibfnamefont {Lawrence~M.}\ \bibnamefont {Widrow}},\ }\bibfield  {title} {\enquote {\bibinfo {title} {{Solutions to the strong CP problem in a world with gravity}},}\ }\href {\doibase 10.1016/0370-2693(92)90491-L} {\bibfield  {journal} {\bibinfo  {journal} {Phys. Lett. B}\ }\textbf {\bibinfo {volume} {282}},\ \bibinfo {pages} {132--136} (\bibinfo {year} {1992})},\ \Eprint {http://arxiv.org/abs/hep-ph/9203206} {arXiv:hep-ph/9203206} \BibitemShut {NoStop}%
\bibitem [{\citenamefont {Barr}\ and\ \citenamefont {Seckel}(1992)}]{Barr:1992qq}%
  \BibitemOpen
  \bibfield  {author} {\bibinfo {author} {\bibfnamefont {Stephen~M.}\ \bibnamefont {Barr}}\ and\ \bibinfo {author} {\bibfnamefont {D.}~\bibnamefont {Seckel}},\ }\bibfield  {title} {\enquote {\bibinfo {title} {{Planck scale corrections to axion models}},}\ }\href {\doibase 10.1103/PhysRevD.46.539} {\bibfield  {journal} {\bibinfo  {journal} {Phys. Rev. D}\ }\textbf {\bibinfo {volume} {46}},\ \bibinfo {pages} {539--549} (\bibinfo {year} {1992})}\BibitemShut {NoStop}%
\bibitem [{\citenamefont {Ghigna}\ \emph {et~al.}(1992)\citenamefont {Ghigna}, \citenamefont {Lusignoli},\ and\ \citenamefont {Roncadelli}}]{Ghigna:1992iv}%
  \BibitemOpen
  \bibfield  {author} {\bibinfo {author} {\bibfnamefont {S.}~\bibnamefont {Ghigna}}, \bibinfo {author} {\bibfnamefont {Maurizio}\ \bibnamefont {Lusignoli}}, \ and\ \bibinfo {author} {\bibfnamefont {M.}~\bibnamefont {Roncadelli}},\ }\bibfield  {title} {\enquote {\bibinfo {title} {{Instability of the invisible axion}},}\ }\href {\doibase 10.1016/0370-2693(92)90019-Z} {\bibfield  {journal} {\bibinfo  {journal} {Phys. Lett. B}\ }\textbf {\bibinfo {volume} {283}},\ \bibinfo {pages} {278--281} (\bibinfo {year} {1992})}\BibitemShut {NoStop}%
\bibitem [{\citenamefont {Dine}(1993)}]{Dine:1992vx}%
  \BibitemOpen
  \bibfield  {author} {\bibinfo {author} {\bibfnamefont {Michael}\ \bibnamefont {Dine}},\ }\bibfield  {title} {\enquote {\bibinfo {title} {{Problems of naturalness: Some lessons from string theory}},}\ }in\ \href@noop {} {\emph {\bibinfo {booktitle} {{Quantum Gravity and Beyond: Essays in Honor of Louis Witten on His Retirement}}}}\ (\bibinfo  {publisher} {World Scientific},\ \bibinfo {address} {Singapore},\ \bibinfo {year} {1993})\ pp.\ \bibinfo {pages} {157--169},\ \Eprint {http://arxiv.org/abs/hep-th/9207045} {arXiv:hep-th/9207045} \BibitemShut {NoStop}%
\bibitem [{\citenamefont {Randall}(1992)}]{Randall:1992ut}%
  \BibitemOpen
  \bibfield  {author} {\bibinfo {author} {\bibfnamefont {Lisa}\ \bibnamefont {Randall}},\ }\bibfield  {title} {\enquote {\bibinfo {title} {{Composite axion models and Planck scale physics}},}\ }\href {\doibase 10.1016/0370-2693(92)91928-3} {\bibfield  {journal} {\bibinfo  {journal} {Phys. Lett. B}\ }\textbf {\bibinfo {volume} {284}},\ \bibinfo {pages} {77--80} (\bibinfo {year} {1992})}\BibitemShut {NoStop}%
\bibitem [{\citenamefont {Witten}(1984)}]{Witten:1984dg}%
  \BibitemOpen
  \bibfield  {author} {\bibinfo {author} {\bibfnamefont {Edward}\ \bibnamefont {Witten}},\ }\bibfield  {title} {\enquote {\bibinfo {title} {{Some Properties of O(32) Superstrings}},}\ }\href {\doibase 10.1016/0370-2693(84)90422-2} {\bibfield  {journal} {\bibinfo  {journal} {Phys. Lett. B}\ }\textbf {\bibinfo {volume} {149}},\ \bibinfo {pages} {351--356} (\bibinfo {year} {1984})}\BibitemShut {NoStop}%
\bibitem [{\citenamefont {Choi}(2004)}]{Choi:2003wr}%
  \BibitemOpen
  \bibfield  {author} {\bibinfo {author} {\bibfnamefont {Kiwoon}\ \bibnamefont {Choi}},\ }\bibfield  {title} {\enquote {\bibinfo {title} {{A QCD axion from higher dimensional gauge field}},}\ }\href {\doibase 10.1103/PhysRevLett.92.101602} {\bibfield  {journal} {\bibinfo  {journal} {Phys. Rev. Lett.}\ }\textbf {\bibinfo {volume} {92}},\ \bibinfo {pages} {101602} (\bibinfo {year} {2004})},\ \Eprint {http://arxiv.org/abs/hep-ph/0308024} {arXiv:hep-ph/0308024} \BibitemShut {NoStop}%
\bibitem [{\citenamefont {Conlon}(2006)}]{Conlon:2006tq}%
  \BibitemOpen
  \bibfield  {author} {\bibinfo {author} {\bibfnamefont {Joseph~P.}\ \bibnamefont {Conlon}},\ }\bibfield  {title} {\enquote {\bibinfo {title} {{The QCD axion and moduli stabilisation}},}\ }\href {\doibase 10.1088/1126-6708/2006/05/078} {\bibfield  {journal} {\bibinfo  {journal} {JHEP}\ }\textbf {\bibinfo {volume} {05}},\ \bibinfo {pages} {078} (\bibinfo {year} {2006})},\ \Eprint {http://arxiv.org/abs/hep-th/0602233} {arXiv:hep-th/0602233} \BibitemShut {NoStop}%
\bibitem [{\citenamefont {Svrcek}\ and\ \citenamefont {Witten}(2006)}]{Svrcek:2006yi}%
  \BibitemOpen
  \bibfield  {author} {\bibinfo {author} {\bibfnamefont {Peter}\ \bibnamefont {Svrcek}}\ and\ \bibinfo {author} {\bibfnamefont {Edward}\ \bibnamefont {Witten}},\ }\bibfield  {title} {\enquote {\bibinfo {title} {{Axions In String Theory}},}\ }\href {\doibase 10.1088/1126-6708/2006/06/051} {\bibfield  {journal} {\bibinfo  {journal} {JHEP}\ }\textbf {\bibinfo {volume} {06}},\ \bibinfo {pages} {051} (\bibinfo {year} {2006})},\ \Eprint {http://arxiv.org/abs/hep-th/0605206} {arXiv:hep-th/0605206} \BibitemShut {NoStop}%
\bibitem [{\citenamefont {Kawasaki}\ and\ \citenamefont {Nakayama}(2013)}]{Kawasaki:2013ae}%
  \BibitemOpen
  \bibfield  {author} {\bibinfo {author} {\bibfnamefont {Masahiro}\ \bibnamefont {Kawasaki}}\ and\ \bibinfo {author} {\bibfnamefont {Kazunori}\ \bibnamefont {Nakayama}},\ }\bibfield  {title} {\enquote {\bibinfo {title} {{Axions: Theory and Cosmological Role}},}\ }\href {\doibase 10.1146/annurev-nucl-102212-170536} {\bibfield  {journal} {\bibinfo  {journal} {Ann. Rev. Nucl. Part. Sci.}\ }\textbf {\bibinfo {volume} {63}},\ \bibinfo {pages} {69--95} (\bibinfo {year} {2013})},\ \Eprint {http://arxiv.org/abs/1301.1123} {arXiv:1301.1123 [hep-ph]} \BibitemShut {NoStop}%
\bibitem [{\citenamefont {Marsh}(2016)}]{Marsh:2015xka}%
  \BibitemOpen
  \bibfield  {author} {\bibinfo {author} {\bibfnamefont {David J.~E.}\ \bibnamefont {Marsh}},\ }\bibfield  {title} {\enquote {\bibinfo {title} {{Axion Cosmology}},}\ }\href {\doibase 10.1016/j.physrep.2016.06.005} {\bibfield  {journal} {\bibinfo  {journal} {Phys. Rept.}\ }\textbf {\bibinfo {volume} {643}},\ \bibinfo {pages} {1--79} (\bibinfo {year} {2016})},\ \Eprint {http://arxiv.org/abs/1510.07633} {arXiv:1510.07633 [astro-ph.CO]} \BibitemShut {NoStop}%
\bibitem [{\citenamefont {Safdi}(2024)}]{Safdi:2022xkm}%
  \BibitemOpen
  \bibfield  {author} {\bibinfo {author} {\bibfnamefont {Benjamin~R.}\ \bibnamefont {Safdi}},\ }\bibfield  {title} {\enquote {\bibinfo {title} {{TASI Lectures on the Particle Physics and Astrophysics of Dark Matter}},}\ }\href {\doibase 10.22323/1.439.0009} {\bibfield  {journal} {\bibinfo  {journal} {PoS}\ }\textbf {\bibinfo {volume} {TASI2022}},\ \bibinfo {pages} {009} (\bibinfo {year} {2024})},\ \Eprint {http://arxiv.org/abs/2303.02169} {arXiv:2303.02169 [hep-ph]} \BibitemShut {NoStop}%
\bibitem [{\citenamefont {O'Hare}(2024)}]{OHare:2024nmr}%
  \BibitemOpen
  \bibfield  {author} {\bibinfo {author} {\bibfnamefont {Ciaran A.~J.}\ \bibnamefont {O'Hare}},\ }\bibfield  {title} {\enquote {\bibinfo {title} {{Cosmology of axion dark matter}},}\ }\href {\doibase 10.22323/1.454.0040} {\bibfield  {journal} {\bibinfo  {journal} {PoS}\ }\textbf {\bibinfo {volume} {COSMICWISPers}},\ \bibinfo {pages} {040} (\bibinfo {year} {2024})},\ \Eprint {http://arxiv.org/abs/2403.17697} {arXiv:2403.17697 [hep-ph]} \BibitemShut {NoStop}%
\bibitem [{\citenamefont {Di~Luzio}\ \emph {et~al.}(2020)\citenamefont {Di~Luzio}, \citenamefont {Giannotti}, \citenamefont {Nardi},\ and\ \citenamefont {Visinelli}}]{DiLuzio:2020wdo}%
  \BibitemOpen
  \bibfield  {author} {\bibinfo {author} {\bibfnamefont {Luca}\ \bibnamefont {Di~Luzio}}, \bibinfo {author} {\bibfnamefont {Maurizio}\ \bibnamefont {Giannotti}}, \bibinfo {author} {\bibfnamefont {Enrico}\ \bibnamefont {Nardi}}, \ and\ \bibinfo {author} {\bibfnamefont {Luca}\ \bibnamefont {Visinelli}},\ }\bibfield  {title} {\enquote {\bibinfo {title} {{The landscape of QCD axion models}},}\ }\href {\doibase 10.1016/j.physrep.2020.06.002} {\bibfield  {journal} {\bibinfo  {journal} {Phys. Rept.}\ }\textbf {\bibinfo {volume} {870}},\ \bibinfo {pages} {1--117} (\bibinfo {year} {2020})},\ \Eprint {http://arxiv.org/abs/2003.01100} {arXiv:2003.01100 [hep-ph]} \BibitemShut {NoStop}%
\bibitem [{\citenamefont {Cicoli}\ \emph {et~al.}(2022)\citenamefont {Cicoli}, \citenamefont {Hebecker}, \citenamefont {Jaeckel},\ and\ \citenamefont {Wittner}}]{Cicoli:2022fzy}%
  \BibitemOpen
  \bibfield  {author} {\bibinfo {author} {\bibfnamefont {Michele}\ \bibnamefont {Cicoli}}, \bibinfo {author} {\bibfnamefont {Arthur}\ \bibnamefont {Hebecker}}, \bibinfo {author} {\bibfnamefont {Joerg}\ \bibnamefont {Jaeckel}}, \ and\ \bibinfo {author} {\bibfnamefont {Manuel}\ \bibnamefont {Wittner}},\ }\bibfield  {title} {\enquote {\bibinfo {title} {{Axions in string theory {\textemdash} slaying the Hydra of dark radiation}},}\ }\href {\doibase 10.1007/JHEP09(2022)198} {\bibfield  {journal} {\bibinfo  {journal} {JHEP}\ }\textbf {\bibinfo {volume} {09}},\ \bibinfo {pages} {198} (\bibinfo {year} {2022})},\ \Eprint {http://arxiv.org/abs/2203.08833} {arXiv:2203.08833 [hep-th]} \BibitemShut {NoStop}%
\bibitem [{\citenamefont {Reece}(2024)}]{Reece:2023czb}%
  \BibitemOpen
  \bibfield  {author} {\bibinfo {author} {\bibfnamefont {Matthew}\ \bibnamefont {Reece}},\ }\bibfield  {title} {\enquote {\bibinfo {title} {{TASI Lectures: (No) Global Symmetries to Axion Physics}},}\ }\href {\doibase 10.22323/1.439.0008} {\bibfield  {journal} {\bibinfo  {journal} {PoS}\ }\textbf {\bibinfo {volume} {TASI2022}},\ \bibinfo {pages} {008} (\bibinfo {year} {2024})},\ \Eprint {http://arxiv.org/abs/2304.08512} {arXiv:2304.08512 [hep-ph]} \BibitemShut {NoStop}%
\bibitem [{\citenamefont {Benabou}\ \emph {et~al.}(2024)\citenamefont {Benabou}, \citenamefont {Bonnefoy}, \citenamefont {Buschmann}, \citenamefont {Kumar},\ and\ \citenamefont {Safdi}}]{Benabou:2023npn}%
  \BibitemOpen
  \bibfield  {author} {\bibinfo {author} {\bibfnamefont {Joshua~N.}\ \bibnamefont {Benabou}}, \bibinfo {author} {\bibfnamefont {Quentin}\ \bibnamefont {Bonnefoy}}, \bibinfo {author} {\bibfnamefont {Malte}\ \bibnamefont {Buschmann}}, \bibinfo {author} {\bibfnamefont {Soubhik}\ \bibnamefont {Kumar}}, \ and\ \bibinfo {author} {\bibfnamefont {Benjamin~R.}\ \bibnamefont {Safdi}},\ }\bibfield  {title} {\enquote {\bibinfo {title} {{Cosmological dynamics of string theory axion strings}},}\ }\href {\doibase 10.1103/PhysRevD.110.035021} {\bibfield  {journal} {\bibinfo  {journal} {Phys. Rev. D}\ }\textbf {\bibinfo {volume} {110}},\ \bibinfo {pages} {035021} (\bibinfo {year} {2024})},\ \Eprint {http://arxiv.org/abs/2312.08425} {arXiv:2312.08425 [hep-ph]} \BibitemShut {NoStop}%
\bibitem [{\citenamefont {Reece}(2025)}]{Reece:2025thc}%
  \BibitemOpen
  \bibfield  {author} {\bibinfo {author} {\bibfnamefont {Matthew}\ \bibnamefont {Reece}},\ }\bibfield  {title} {\enquote {\bibinfo {title} {{Extra-dimensional axion expectations}},}\ }\href {\doibase 10.1007/JHEP07(2025)130} {\bibfield  {journal} {\bibinfo  {journal} {JHEP}\ }\textbf {\bibinfo {volume} {07}},\ \bibinfo {pages} {130} (\bibinfo {year} {2025})},\ \Eprint {http://arxiv.org/abs/2406.08543} {arXiv:2406.08543 [hep-ph]} \BibitemShut {NoStop}%
\bibitem [{\citenamefont {Lu}\ \emph {et~al.}(2024)\citenamefont {Lu}, \citenamefont {Reece},\ and\ \citenamefont {Sun}}]{Lu:2023ayc}%
  \BibitemOpen
  \bibfield  {author} {\bibinfo {author} {\bibfnamefont {Qianshu}\ \bibnamefont {Lu}}, \bibinfo {author} {\bibfnamefont {Matthew}\ \bibnamefont {Reece}}, \ and\ \bibinfo {author} {\bibfnamefont {Zhiquan}\ \bibnamefont {Sun}},\ }\bibfield  {title} {\enquote {\bibinfo {title} {{The quality/cosmology tension for a post-inflation QCD axion}},}\ }\href {\doibase 10.1007/JHEP07(2024)227} {\bibfield  {journal} {\bibinfo  {journal} {JHEP}\ }\textbf {\bibinfo {volume} {07}},\ \bibinfo {pages} {227} (\bibinfo {year} {2024})},\ \Eprint {http://arxiv.org/abs/2312.07650} {arXiv:2312.07650 [hep-ph]} \BibitemShut {NoStop}%
\bibitem [{\citenamefont {Axenides}\ \emph {et~al.}(1983)\citenamefont {Axenides}, \citenamefont {Brandenberger},\ and\ \citenamefont {Turner}}]{Axenides:1983hj}%
  \BibitemOpen
  \bibfield  {author} {\bibinfo {author} {\bibfnamefont {Minos}\ \bibnamefont {Axenides}}, \bibinfo {author} {\bibfnamefont {Robert~H.}\ \bibnamefont {Brandenberger}}, \ and\ \bibinfo {author} {\bibfnamefont {Michael~S.}\ \bibnamefont {Turner}},\ }\bibfield  {title} {\enquote {\bibinfo {title} {{Development of Axion Perturbations in an Axion Dominated Universe}},}\ }\href {\doibase 10.1016/0370-2693(83)90586-5} {\bibfield  {journal} {\bibinfo  {journal} {Phys. Lett. B}\ }\textbf {\bibinfo {volume} {126}},\ \bibinfo {pages} {178--182} (\bibinfo {year} {1983})}\BibitemShut {NoStop}%
\bibitem [{\citenamefont {Linde}(1984)}]{Linde:1984ti}%
  \BibitemOpen
  \bibfield  {author} {\bibinfo {author} {\bibfnamefont {Andrei~D.}\ \bibnamefont {Linde}},\ }\bibfield  {title} {\enquote {\bibinfo {title} {{Generation of Isothermal Density Perturbations in the Inflationary Universe}},}\ }\href@noop {} {\bibfield  {journal} {\bibinfo  {journal} {JETP Lett.}\ }\textbf {\bibinfo {volume} {40}},\ \bibinfo {pages} {1333--1336} (\bibinfo {year} {1984})}\BibitemShut {NoStop}%
\bibitem [{\citenamefont {Linde}(1985)}]{Linde:1985yf}%
  \BibitemOpen
  \bibfield  {author} {\bibinfo {author} {\bibfnamefont {Andrei~D.}\ \bibnamefont {Linde}},\ }\bibfield  {title} {\enquote {\bibinfo {title} {{Generation of Isothermal Density Perturbations in the Inflationary Universe}},}\ }\href {\doibase 10.1016/0370-2693(85)90436-8} {\bibfield  {journal} {\bibinfo  {journal} {Phys. Lett. B}\ }\textbf {\bibinfo {volume} {158}},\ \bibinfo {pages} {375--380} (\bibinfo {year} {1985})}\BibitemShut {NoStop}%
\bibitem [{\citenamefont {Seckel}\ and\ \citenamefont {Turner}(1985)}]{Seckel:1985tj}%
  \BibitemOpen
  \bibfield  {author} {\bibinfo {author} {\bibfnamefont {D.}~\bibnamefont {Seckel}}\ and\ \bibinfo {author} {\bibfnamefont {Michael~S.}\ \bibnamefont {Turner}},\ }\bibfield  {title} {\enquote {\bibinfo {title} {{Isothermal Density Perturbations in an Axion Dominated Inflationary Universe}},}\ }\href {\doibase 10.1103/PhysRevD.32.3178} {\bibfield  {journal} {\bibinfo  {journal} {Phys. Rev. D}\ }\textbf {\bibinfo {volume} {32}},\ \bibinfo {pages} {3178} (\bibinfo {year} {1985})}\BibitemShut {NoStop}%
\bibitem [{\citenamefont {Lyth}(1990)}]{Lyth:1989pb}%
  \BibitemOpen
  \bibfield  {author} {\bibinfo {author} {\bibfnamefont {David~H.}\ \bibnamefont {Lyth}},\ }\bibfield  {title} {\enquote {\bibinfo {title} {{A Limit on the Inflationary Energy Density From Axion Isocurvature Fluctuations}},}\ }\href {\doibase 10.1016/0370-2693(90)90374-F} {\bibfield  {journal} {\bibinfo  {journal} {Phys. Lett. B}\ }\textbf {\bibinfo {volume} {236}},\ \bibinfo {pages} {408--410} (\bibinfo {year} {1990})}\BibitemShut {NoStop}%
\bibitem [{\citenamefont {Akrami}\ \emph {et~al.}(2020)\citenamefont {Akrami} \emph {et~al.}}]{Planck:2018jri}%
  \BibitemOpen
  \bibfield  {author} {\bibinfo {author} {\bibfnamefont {Y.}~\bibnamefont {Akrami}} \emph {et~al.} (\bibinfo {collaboration} {Planck}),\ }\bibfield  {title} {\enquote {\bibinfo {title} {{Planck 2018 results. X. Constraints on inflation}},}\ }\href {\doibase 10.1051/0004-6361/201833887} {\bibfield  {journal} {\bibinfo  {journal} {Astron. Astrophys.}\ }\textbf {\bibinfo {volume} {641}},\ \bibinfo {pages} {A10} (\bibinfo {year} {2020})},\ \Eprint {http://arxiv.org/abs/1807.06211} {arXiv:1807.06211 [astro-ph.CO]} \BibitemShut {NoStop}%
\bibitem [{\citenamefont {Chakraborty}\ \emph {et~al.}(2026)\citenamefont {Chakraborty}, \citenamefont {Cheng}, \citenamefont {Reece},\ and\ \citenamefont {Wang}}]{Chakraborty:2025lyp}%
  \BibitemOpen
  \bibfield  {author} {\bibinfo {author} {\bibfnamefont {Priyesh}\ \bibnamefont {Chakraborty}}, \bibinfo {author} {\bibfnamefont {Junyi}\ \bibnamefont {Cheng}}, \bibinfo {author} {\bibfnamefont {Matthew}\ \bibnamefont {Reece}}, \ and\ \bibinfo {author} {\bibfnamefont {Zekai}\ \bibnamefont {Wang}},\ }\bibfield  {title} {\enquote {\bibinfo {title} {{A step in flux to suppress axion isocurvature}},}\ }\href {\doibase 10.1007/JHEP03(2026)046} {\bibfield  {journal} {\bibinfo  {journal} {JHEP}\ }\textbf {\bibinfo {volume} {03}},\ \bibinfo {pages} {046} (\bibinfo {year} {2026})},\ \Eprint {http://arxiv.org/abs/2507.12519} {arXiv:2507.12519 [hep-ph]} \BibitemShut {NoStop}%
\bibitem [{\citenamefont {Verner}(2026)}]{Verner:2026cbn}%
  \BibitemOpen
  \bibfield  {author} {\bibinfo {author} {\bibfnamefont {Sarunas}\ \bibnamefont {Verner}},\ }\bibfield  {title} {\enquote {\bibinfo {title} {{Axion isocurvature and the model-building problem of low-scale inflation}},}\ }\href@noop {} {\  (\bibinfo {year} {2026})},\ \Eprint {http://arxiv.org/abs/2607.22809} {arXiv:2607.22809 [hep-ph]} \BibitemShut {NoStop}%
\bibitem [{\citenamefont {Jeong}\ and\ \citenamefont {Takahashi}(2013)}]{Jeong:2013xta}%
  \BibitemOpen
  \bibfield  {author} {\bibinfo {author} {\bibfnamefont {Kwang~Sik}\ \bibnamefont {Jeong}}\ and\ \bibinfo {author} {\bibfnamefont {Fuminobu}\ \bibnamefont {Takahashi}},\ }\bibfield  {title} {\enquote {\bibinfo {title} {{Suppressing Isocurvature Perturbations of QCD Axion Dark Matter}},}\ }\href {\doibase 10.1016/j.physletb.2013.10.061} {\bibfield  {journal} {\bibinfo  {journal} {Phys. Lett. B}\ }\textbf {\bibinfo {volume} {727}},\ \bibinfo {pages} {448--451} (\bibinfo {year} {2013})},\ \Eprint {http://arxiv.org/abs/1304.8131} {arXiv:1304.8131 [hep-ph]} \BibitemShut {NoStop}%
\bibitem [{\citenamefont {Takahashi}\ and\ \citenamefont {Yamada}(2015)}]{Takahashi:2015waa}%
  \BibitemOpen
  \bibfield  {author} {\bibinfo {author} {\bibfnamefont {Fuminobu}\ \bibnamefont {Takahashi}}\ and\ \bibinfo {author} {\bibfnamefont {Masaki}\ \bibnamefont {Yamada}},\ }\bibfield  {title} {\enquote {\bibinfo {title} {{Strongly broken Peccei-Quinn symmetry in the early Universe}},}\ }\href {\doibase 10.1088/1475-7516/2015/10/010} {\bibfield  {journal} {\bibinfo  {journal} {JCAP}\ }\textbf {\bibinfo {volume} {10}},\ \bibinfo {pages} {010} (\bibinfo {year} {2015})},\ \Eprint {http://arxiv.org/abs/1507.06387} {arXiv:1507.06387 [hep-ph]} \BibitemShut {NoStop}%
\bibitem [{\citenamefont {Co}\ \emph {et~al.}(2019{\natexlab{a}})\citenamefont {Co}, \citenamefont {Gonzalez},\ and\ \citenamefont {Harigaya}}]{Co:2018mho}%
  \BibitemOpen
  \bibfield  {author} {\bibinfo {author} {\bibfnamefont {Raymond~T.}\ \bibnamefont {Co}}, \bibinfo {author} {\bibfnamefont {Eric}\ \bibnamefont {Gonzalez}}, \ and\ \bibinfo {author} {\bibfnamefont {Keisuke}\ \bibnamefont {Harigaya}},\ }\bibfield  {title} {\enquote {\bibinfo {title} {{Axion Misalignment Driven to the Hilltop}},}\ }\href {\doibase 10.1007/JHEP05(2019)163} {\bibfield  {journal} {\bibinfo  {journal} {JHEP}\ }\textbf {\bibinfo {volume} {05}},\ \bibinfo {pages} {163} (\bibinfo {year} {2019}{\natexlab{a}})},\ \Eprint {http://arxiv.org/abs/1812.11192} {arXiv:1812.11192 [hep-ph]} \BibitemShut {NoStop}%
\bibitem [{\citenamefont {Co}\ \emph {et~al.}(2019{\natexlab{b}})\citenamefont {Co}, \citenamefont {Gonzalez},\ and\ \citenamefont {Harigaya}}]{Co:2018phi}%
  \BibitemOpen
  \bibfield  {author} {\bibinfo {author} {\bibfnamefont {Raymond~T.}\ \bibnamefont {Co}}, \bibinfo {author} {\bibfnamefont {Eric}\ \bibnamefont {Gonzalez}}, \ and\ \bibinfo {author} {\bibfnamefont {Keisuke}\ \bibnamefont {Harigaya}},\ }\bibfield  {title} {\enquote {\bibinfo {title} {{Axion Misalignment Driven to the Bottom}},}\ }\href {\doibase 10.1007/JHEP05(2019)162} {\bibfield  {journal} {\bibinfo  {journal} {JHEP}\ }\textbf {\bibinfo {volume} {05}},\ \bibinfo {pages} {162} (\bibinfo {year} {2019}{\natexlab{b}})},\ \Eprint {http://arxiv.org/abs/1812.11186} {arXiv:1812.11186 [hep-ph]} \BibitemShut {NoStop}%
\bibitem [{\citenamefont {Kitano}\ and\ \citenamefont {Yin}(2021)}]{Kitano:2021fdl}%
  \BibitemOpen
  \bibfield  {author} {\bibinfo {author} {\bibfnamefont {Ryuichiro}\ \bibnamefont {Kitano}}\ and\ \bibinfo {author} {\bibfnamefont {Wen}\ \bibnamefont {Yin}},\ }\bibfield  {title} {\enquote {\bibinfo {title} {{Strong CP problem and axion dark matter with small instantons}},}\ }\href {\doibase 10.1007/JHEP07(2021)078} {\bibfield  {journal} {\bibinfo  {journal} {JHEP}\ }\textbf {\bibinfo {volume} {07}},\ \bibinfo {pages} {078} (\bibinfo {year} {2021})},\ \Eprint {http://arxiv.org/abs/2103.08598} {arXiv:2103.08598 [hep-ph]} \BibitemShut {NoStop}%
\bibitem [{\citenamefont {Koutsangelas}(2023)}]{Koutsangelas:2022lte}%
  \BibitemOpen
  \bibfield  {author} {\bibinfo {author} {\bibfnamefont {Emmanouil}\ \bibnamefont {Koutsangelas}},\ }\bibfield  {title} {\enquote {\bibinfo {title} {{Removing the cosmological bound on the axion scale in the Kim-Shifman-Vainshtein-Zakharov and Dine-Fischler-Srednicki-Zhitnitsky models}},}\ }\href {\doibase 10.1103/PhysRevD.107.095009} {\bibfield  {journal} {\bibinfo  {journal} {Phys. Rev. D}\ }\textbf {\bibinfo {volume} {107}},\ \bibinfo {pages} {095009} (\bibinfo {year} {2023})},\ \Eprint {http://arxiv.org/abs/2212.07822} {arXiv:2212.07822 [hep-ph]} \BibitemShut {NoStop}%
\bibitem [{\citenamefont {Kitano}\ \emph {et~al.}(2023)\citenamefont {Kitano}, \citenamefont {Suzuki},\ and\ \citenamefont {Yin}}]{Kitano:2023mra}%
  \BibitemOpen
  \bibfield  {author} {\bibinfo {author} {\bibfnamefont {Ryuichiro}\ \bibnamefont {Kitano}}, \bibinfo {author} {\bibfnamefont {Motoo}\ \bibnamefont {Suzuki}}, \ and\ \bibinfo {author} {\bibfnamefont {Wen}\ \bibnamefont {Yin}},\ }\bibfield  {title} {\enquote {\bibinfo {title} {{Role of QCD in moduli stabilization during inflation and axion dark matter}},}\ }\href {\doibase 10.1007/JHEP11(2023)103} {\bibfield  {journal} {\bibinfo  {journal} {JHEP}\ }\textbf {\bibinfo {volume} {11}},\ \bibinfo {pages} {103} (\bibinfo {year} {2023})},\ \Eprint {http://arxiv.org/abs/2307.15059} {arXiv:2307.15059 [hep-ph]} \BibitemShut {NoStop}%
\bibitem [{\citenamefont {Wada}\ and\ \citenamefont {Yin}(2025)}]{Wada:2024txn}%
  \BibitemOpen
  \bibfield  {author} {\bibinfo {author} {\bibfnamefont {Juntaro}\ \bibnamefont {Wada}}\ and\ \bibinfo {author} {\bibfnamefont {Wen}\ \bibnamefont {Yin}},\ }\bibfield  {title} {\enquote {\bibinfo {title} {{Gauge Coupling Jump and Small Instantons from a Large Nonminimal Coupling}},}\ }\href {\doibase 10.1093/ptep/ptaf070} {\bibfield  {journal} {\bibinfo  {journal} {PTEP}\ }\textbf {\bibinfo {volume} {2025}},\ \bibinfo {pages} {063B02} (\bibinfo {year} {2025})},\ \Eprint {http://arxiv.org/abs/2411.00768} {arXiv:2411.00768 [hep-ph]} \BibitemShut {NoStop}%
\bibitem [{\citenamefont {Freese}\ \emph {et~al.}(2026)\citenamefont {Freese}, \citenamefont {Sfakianakis},\ and\ \citenamefont {Shams Es~Haghi}}]{Freese:2026xax}%
  \BibitemOpen
  \bibfield  {author} {\bibinfo {author} {\bibfnamefont {Katherine}\ \bibnamefont {Freese}}, \bibinfo {author} {\bibfnamefont {Evangelos~I.}\ \bibnamefont {Sfakianakis}}, \ and\ \bibinfo {author} {\bibfnamefont {Barmak}\ \bibnamefont {Shams Es~Haghi}},\ }\bibfield  {title} {\enquote {\bibinfo {title} {{Isocurvature-Free QCD Axion Dark Matter from Inflaton-Driven Early QCD: the Necessity of Inflationary Plateaus}},}\ }\href@noop {} {\  (\bibinfo {year} {2026})},\ \Eprint {http://arxiv.org/abs/2605.15192} {arXiv:2605.15192 [astro-ph.CO]} \BibitemShut {NoStop}%
\bibitem [{\citenamefont {Sfakianakis}\ \emph {et~al.}(2026)\citenamefont {Sfakianakis}, \citenamefont {Shams Es~Haghi},\ and\ \citenamefont {Freese}}]{Sfakianakis:2026rge}%
  \BibitemOpen
  \bibfield  {author} {\bibinfo {author} {\bibfnamefont {Evangelos~I.}\ \bibnamefont {Sfakianakis}}, \bibinfo {author} {\bibfnamefont {Barmak}\ \bibnamefont {Shams Es~Haghi}}, \ and\ \bibinfo {author} {\bibfnamefont {Katherine}\ \bibnamefont {Freese}},\ }\bibfield  {title} {\enquote {\bibinfo {title} {{Phenomenology of Inflaton-Driven Early QCD Confinement and Solution to Axion Isocurvature Problem}},}\ }\href@noop {} {\  (\bibinfo {year} {2026})},\ \Eprint {http://arxiv.org/abs/2606.06484} {arXiv:2606.06484 [astro-ph.CO]} \BibitemShut {NoStop}%
\bibitem [{\citenamefont {Dine}\ and\ \citenamefont {Anisimov}(2005)}]{Dine:2004cq}%
  \BibitemOpen
  \bibfield  {author} {\bibinfo {author} {\bibfnamefont {Michael}\ \bibnamefont {Dine}}\ and\ \bibinfo {author} {\bibfnamefont {Alexey}\ \bibnamefont {Anisimov}},\ }\bibfield  {title} {\enquote {\bibinfo {title} {{Is there a Peccei-Quinn phase transition?}}}\ }\href {\doibase 10.1088/1475-7516/2005/07/009} {\bibfield  {journal} {\bibinfo  {journal} {JCAP}\ }\textbf {\bibinfo {volume} {07}},\ \bibinfo {pages} {009} (\bibinfo {year} {2005})},\ \Eprint {http://arxiv.org/abs/hep-ph/0405256} {arXiv:hep-ph/0405256} \BibitemShut {NoStop}%
\bibitem [{\citenamefont {Dine}\ and\ \citenamefont {Stephenson-Haskins}(2015)}]{Dine:2014gba}%
  \BibitemOpen
  \bibfield  {author} {\bibinfo {author} {\bibfnamefont {Michael}\ \bibnamefont {Dine}}\ and\ \bibinfo {author} {\bibfnamefont {Laurel}\ \bibnamefont {Stephenson-Haskins}},\ }\bibfield  {title} {\enquote {\bibinfo {title} {{Hybrid Inflation with Planck Scale Fields}},}\ }\href {\doibase 10.1007/JHEP09(2015)208} {\bibfield  {journal} {\bibinfo  {journal} {JHEP}\ }\textbf {\bibinfo {volume} {09}},\ \bibinfo {pages} {208} (\bibinfo {year} {2015})},\ \Eprint {http://arxiv.org/abs/1408.0046} {arXiv:1408.0046 [hep-ph]} \BibitemShut {NoStop}%
\bibitem [{\citenamefont {Higaki}\ \emph {et~al.}(2014)\citenamefont {Higaki}, \citenamefont {Jeong},\ and\ \citenamefont {Takahashi}}]{Higaki:2014ooa}%
  \BibitemOpen
  \bibfield  {author} {\bibinfo {author} {\bibfnamefont {Tetsutaro}\ \bibnamefont {Higaki}}, \bibinfo {author} {\bibfnamefont {Kwang~Sik}\ \bibnamefont {Jeong}}, \ and\ \bibinfo {author} {\bibfnamefont {Fuminobu}\ \bibnamefont {Takahashi}},\ }\bibfield  {title} {\enquote {\bibinfo {title} {{Solving the Tension between High-Scale Inflation and Axion Isocurvature Perturbations}},}\ }\href {\doibase 10.1016/j.physletb.2014.05.014} {\bibfield  {journal} {\bibinfo  {journal} {Phys. Lett. B}\ }\textbf {\bibinfo {volume} {734}},\ \bibinfo {pages} {21--26} (\bibinfo {year} {2014})},\ \Eprint {http://arxiv.org/abs/1403.4186} {arXiv:1403.4186 [hep-ph]} \BibitemShut {NoStop}%
\bibitem [{\citenamefont {Kawasaki}\ \emph {et~al.}(2015)\citenamefont {Kawasaki}, \citenamefont {Yamada},\ and\ \citenamefont {Yanagida}}]{Kawasaki:2015lea}%
  \BibitemOpen
  \bibfield  {author} {\bibinfo {author} {\bibfnamefont {Masahiro}\ \bibnamefont {Kawasaki}}, \bibinfo {author} {\bibfnamefont {Masaki}\ \bibnamefont {Yamada}}, \ and\ \bibinfo {author} {\bibfnamefont {Tsutomu~T.}\ \bibnamefont {Yanagida}},\ }\bibfield  {title} {\enquote {\bibinfo {title} {{Cosmologically safe QCD axion as a present from extra dimension}},}\ }\href {\doibase 10.1016/j.physletb.2015.08.043} {\bibfield  {journal} {\bibinfo  {journal} {Phys. Lett. B}\ }\textbf {\bibinfo {volume} {750}},\ \bibinfo {pages} {12--16} (\bibinfo {year} {2015})},\ \Eprint {http://arxiv.org/abs/1506.05214} {arXiv:1506.05214 [hep-ph]} \BibitemShut {NoStop}%
\bibitem [{\citenamefont {Berbig}(2024)}]{Berbig:2024ufe}%
  \BibitemOpen
  \bibfield  {author} {\bibinfo {author} {\bibfnamefont {Maximilian}\ \bibnamefont {Berbig}},\ }\bibfield  {title} {\enquote {\bibinfo {title} {{Minimal solution to the axion isocurvature problem from nonminimal coupling}},}\ }\href {\doibase 10.1103/PhysRevD.110.095008} {\bibfield  {journal} {\bibinfo  {journal} {Phys. Rev. D}\ }\textbf {\bibinfo {volume} {110}},\ \bibinfo {pages} {095008} (\bibinfo {year} {2024})},\ \Eprint {http://arxiv.org/abs/2404.06441} {arXiv:2404.06441 [hep-ph]} \BibitemShut {NoStop}%
\bibitem [{\citenamefont {Kawasaki}\ \emph {et~al.}(2016{\natexlab{a}})\citenamefont {Kawasaki}, \citenamefont {Takahashi},\ and\ \citenamefont {Yamada}}]{Kawasaki:2015lpf}%
  \BibitemOpen
  \bibfield  {author} {\bibinfo {author} {\bibfnamefont {Masahiro}\ \bibnamefont {Kawasaki}}, \bibinfo {author} {\bibfnamefont {Fuminobu}\ \bibnamefont {Takahashi}}, \ and\ \bibinfo {author} {\bibfnamefont {Masaki}\ \bibnamefont {Yamada}},\ }\bibfield  {title} {\enquote {\bibinfo {title} {{Suppressing the QCD Axion Abundance by Hidden Monopoles}},}\ }\href {\doibase 10.1016/j.physletb.2015.12.075} {\bibfield  {journal} {\bibinfo  {journal} {Phys. Lett. B}\ }\textbf {\bibinfo {volume} {753}},\ \bibinfo {pages} {677--681} (\bibinfo {year} {2016}{\natexlab{a}})},\ \Eprint {http://arxiv.org/abs/1511.05030} {arXiv:1511.05030 [hep-ph]} \BibitemShut {NoStop}%
\bibitem [{\citenamefont {Nomura}\ \emph {et~al.}(2016)\citenamefont {Nomura}, \citenamefont {Rajendran},\ and\ \citenamefont {Sanches}}]{Nomura:2015xil}%
  \BibitemOpen
  \bibfield  {author} {\bibinfo {author} {\bibfnamefont {Yasunori}\ \bibnamefont {Nomura}}, \bibinfo {author} {\bibfnamefont {Surjeet}\ \bibnamefont {Rajendran}}, \ and\ \bibinfo {author} {\bibfnamefont {Fabio}\ \bibnamefont {Sanches}},\ }\bibfield  {title} {\enquote {\bibinfo {title} {{Axion Isocurvature and Magnetic Monopoles}},}\ }\href {\doibase 10.1103/PhysRevLett.116.141803} {\bibfield  {journal} {\bibinfo  {journal} {Phys. Rev. Lett.}\ }\textbf {\bibinfo {volume} {116}},\ \bibinfo {pages} {141803} (\bibinfo {year} {2016})},\ \Eprint {http://arxiv.org/abs/1511.06347} {arXiv:1511.06347 [hep-ph]} \BibitemShut {NoStop}%
\bibitem [{\citenamefont {Houston}\ and\ \citenamefont {Li}(2017)}]{Houston:2017kwe}%
  \BibitemOpen
  \bibfield  {author} {\bibinfo {author} {\bibfnamefont {Nick}\ \bibnamefont {Houston}}\ and\ \bibinfo {author} {\bibfnamefont {Tianjun}\ \bibnamefont {Li}},\ }\bibfield  {title} {\enquote {\bibinfo {title} {{GUT monopoles, the Witten effect and QCD axion phenomenology}},}\ }\href@noop {} {\  (\bibinfo {year} {2017})},\ \Eprint {http://arxiv.org/abs/1711.05721} {arXiv:1711.05721 [hep-ph]} \BibitemShut {NoStop}%
\bibitem [{\citenamefont {Kawasaki}\ \emph {et~al.}(2018{\natexlab{a}})\citenamefont {Kawasaki}, \citenamefont {Takahashi},\ and\ \citenamefont {Yamada}}]{Kawasaki:2017xwt}%
  \BibitemOpen
  \bibfield  {author} {\bibinfo {author} {\bibfnamefont {Masahiro}\ \bibnamefont {Kawasaki}}, \bibinfo {author} {\bibfnamefont {Fuminobu}\ \bibnamefont {Takahashi}}, \ and\ \bibinfo {author} {\bibfnamefont {Masaki}\ \bibnamefont {Yamada}},\ }\bibfield  {title} {\enquote {\bibinfo {title} {{Adiabatic suppression of the axion abundance and isocurvature due to coupling to hidden monopoles}},}\ }\href {\doibase 10.1007/JHEP01(2018)053} {\bibfield  {journal} {\bibinfo  {journal} {JHEP}\ }\textbf {\bibinfo {volume} {01}},\ \bibinfo {pages} {053} (\bibinfo {year} {2018}{\natexlab{a}})},\ \Eprint {http://arxiv.org/abs/1708.06047} {arXiv:1708.06047 [hep-ph]} \BibitemShut {NoStop}%
\bibitem [{\citenamefont {Kitajima}\ and\ \citenamefont {Takahashi}(2020)}]{Kitajima:2020kig}%
  \BibitemOpen
  \bibfield  {author} {\bibinfo {author} {\bibfnamefont {Naoya}\ \bibnamefont {Kitajima}}\ and\ \bibinfo {author} {\bibfnamefont {Fuminobu}\ \bibnamefont {Takahashi}},\ }\bibfield  {title} {\enquote {\bibinfo {title} {{Primordial Black Holes from QCD Axion Bubbles}},}\ }\href {\doibase 10.1088/1475-7516/2020/11/060} {\bibfield  {journal} {\bibinfo  {journal} {JCAP}\ }\textbf {\bibinfo {volume} {11}},\ \bibinfo {pages} {060} (\bibinfo {year} {2020})},\ \Eprint {http://arxiv.org/abs/2006.13137} {arXiv:2006.13137 [hep-ph]} \BibitemShut {NoStop}%
\bibitem [{\citenamefont {Banerjee}\ and\ \citenamefont {Buen-Abad}(2025)}]{Banerjee:2024ykz}%
  \BibitemOpen
  \bibfield  {author} {\bibinfo {author} {\bibfnamefont {Abhishek}\ \bibnamefont {Banerjee}}\ and\ \bibinfo {author} {\bibfnamefont {Manuel~A.}\ \bibnamefont {Buen-Abad}},\ }\bibfield  {title} {\enquote {\bibinfo {title} {{Dynamical axion misalignment from the Witten effect}},}\ }\href {\doibase 10.1007/JHEP02(2025)078} {\bibfield  {journal} {\bibinfo  {journal} {JHEP}\ }\textbf {\bibinfo {volume} {02}},\ \bibinfo {pages} {078} (\bibinfo {year} {2025})},\ \Eprint {http://arxiv.org/abs/2410.21369} {arXiv:2410.21369 [hep-ph]} \BibitemShut {NoStop}%
\bibitem [{\citenamefont {Higaki}\ \emph {et~al.}(2016)\citenamefont {Higaki}, \citenamefont {Jeong}, \citenamefont {Kitajima},\ and\ \citenamefont {Takahashi}}]{Higaki:2016yqk}%
  \BibitemOpen
  \bibfield  {author} {\bibinfo {author} {\bibfnamefont {Tetsutaro}\ \bibnamefont {Higaki}}, \bibinfo {author} {\bibfnamefont {Kwang~Sik}\ \bibnamefont {Jeong}}, \bibinfo {author} {\bibfnamefont {Naoya}\ \bibnamefont {Kitajima}}, \ and\ \bibinfo {author} {\bibfnamefont {Fuminobu}\ \bibnamefont {Takahashi}},\ }\bibfield  {title} {\enquote {\bibinfo {title} {{Quality of the Peccei-Quinn symmetry in the Aligned QCD Axion and Cosmological Implications}},}\ }\href {\doibase 10.1007/JHEP06(2016)150} {\bibfield  {journal} {\bibinfo  {journal} {JHEP}\ }\textbf {\bibinfo {volume} {06}},\ \bibinfo {pages} {150} (\bibinfo {year} {2016})},\ \Eprint {http://arxiv.org/abs/1603.02090} {arXiv:1603.02090 [hep-ph]} \BibitemShut {NoStop}%
\bibitem [{\citenamefont {Jeong}\ \emph {et~al.}(2022)\citenamefont {Jeong}, \citenamefont {Matsukawa}, \citenamefont {Nakagawa},\ and\ \citenamefont {Takahashi}}]{Jeong:2022kdr}%
  \BibitemOpen
  \bibfield  {author} {\bibinfo {author} {\bibfnamefont {Kwang~Sik}\ \bibnamefont {Jeong}}, \bibinfo {author} {\bibfnamefont {Kohei}\ \bibnamefont {Matsukawa}}, \bibinfo {author} {\bibfnamefont {Shota}\ \bibnamefont {Nakagawa}}, \ and\ \bibinfo {author} {\bibfnamefont {Fuminobu}\ \bibnamefont {Takahashi}},\ }\bibfield  {title} {\enquote {\bibinfo {title} {{Cosmological effects of Peccei-Quinn symmetry breaking on QCD axion dark matter}},}\ }\href {\doibase 10.1088/1475-7516/2022/03/026} {\bibfield  {journal} {\bibinfo  {journal} {JCAP}\ }\textbf {\bibinfo {volume} {03}},\ \bibinfo {pages} {026} (\bibinfo {year} {2022})},\ \Eprint {http://arxiv.org/abs/2201.00681} {arXiv:2201.00681 [hep-ph]} \BibitemShut {NoStop}%
\bibitem [{\citenamefont {Linde}(1991)}]{Linde:1991km}%
  \BibitemOpen
  \bibfield  {author} {\bibinfo {author} {\bibfnamefont {Andrei~D.}\ \bibnamefont {Linde}},\ }\bibfield  {title} {\enquote {\bibinfo {title} {{Axions in inflationary cosmology}},}\ }\href {\doibase 10.1016/0370-2693(91)90130-I} {\bibfield  {journal} {\bibinfo  {journal} {Phys. Lett. B}\ }\textbf {\bibinfo {volume} {259}},\ \bibinfo {pages} {38--47} (\bibinfo {year} {1991})}\BibitemShut {NoStop}%
\bibitem [{\citenamefont {Kawasaki}\ \emph {et~al.}(1996)\citenamefont {Kawasaki}, \citenamefont {Sugiyama},\ and\ \citenamefont {Yanagida}}]{Kawasaki:1995ta}%
  \BibitemOpen
  \bibfield  {author} {\bibinfo {author} {\bibfnamefont {M.}~\bibnamefont {Kawasaki}}, \bibinfo {author} {\bibfnamefont {Naoshi}\ \bibnamefont {Sugiyama}}, \ and\ \bibinfo {author} {\bibfnamefont {T.}~\bibnamefont {Yanagida}},\ }\bibfield  {title} {\enquote {\bibinfo {title} {{Isocurvature and adiabatic fluctuations of axion in chaotic inflation models and large scale structure}},}\ }\href {\doibase 10.1103/PhysRevD.54.2442} {\bibfield  {journal} {\bibinfo  {journal} {Phys. Rev. D}\ }\textbf {\bibinfo {volume} {54}},\ \bibinfo {pages} {2442--2446} (\bibinfo {year} {1996})},\ \Eprint {http://arxiv.org/abs/hep-ph/9512368} {arXiv:hep-ph/9512368} \BibitemShut {NoStop}%
\bibitem [{\citenamefont {Kasuya}\ \emph {et~al.}(1997{\natexlab{a}})\citenamefont {Kasuya}, \citenamefont {Kawasaki},\ and\ \citenamefont {Yanagida}}]{Kasuya:1996ns}%
  \BibitemOpen
  \bibfield  {author} {\bibinfo {author} {\bibfnamefont {S.}~\bibnamefont {Kasuya}}, \bibinfo {author} {\bibfnamefont {M.}~\bibnamefont {Kawasaki}}, \ and\ \bibinfo {author} {\bibfnamefont {T.}~\bibnamefont {Yanagida}},\ }\bibfield  {title} {\enquote {\bibinfo {title} {{Cosmological axion problem in chaotic inflationary universe}},}\ }\href {\doibase 10.1016/S0370-2693(97)00809-5} {\bibfield  {journal} {\bibinfo  {journal} {Phys. Lett. B}\ }\textbf {\bibinfo {volume} {409}},\ \bibinfo {pages} {94--100} (\bibinfo {year} {1997}{\natexlab{a}})},\ \Eprint {http://arxiv.org/abs/hep-ph/9608405} {arXiv:hep-ph/9608405} \BibitemShut {NoStop}%
\bibitem [{\citenamefont {Kasuya}\ \emph {et~al.}(1997{\natexlab{b}})\citenamefont {Kasuya}, \citenamefont {Kawasaki},\ and\ \citenamefont {Yanagida}}]{Kasuya:1997td}%
  \BibitemOpen
  \bibfield  {author} {\bibinfo {author} {\bibfnamefont {S.}~\bibnamefont {Kasuya}}, \bibinfo {author} {\bibfnamefont {M.}~\bibnamefont {Kawasaki}}, \ and\ \bibinfo {author} {\bibfnamefont {T.}~\bibnamefont {Yanagida}},\ }\bibfield  {title} {\enquote {\bibinfo {title} {{Domain wall problem of axion and isocurvature fluctuations in chaotic inflation models}},}\ }\href {\doibase 10.1016/S0370-2693(97)01270-7} {\bibfield  {journal} {\bibinfo  {journal} {Phys. Lett. B}\ }\textbf {\bibinfo {volume} {415}},\ \bibinfo {pages} {117--121} (\bibinfo {year} {1997}{\natexlab{b}})},\ \Eprint {http://arxiv.org/abs/hep-ph/9709202} {arXiv:hep-ph/9709202} \BibitemShut {NoStop}%
\bibitem [{\citenamefont {Kawasaki}\ \emph {et~al.}(2013)\citenamefont {Kawasaki}, \citenamefont {Yanagida},\ and\ \citenamefont {Yoshino}}]{Kawasaki:2013iha}%
  \BibitemOpen
  \bibfield  {author} {\bibinfo {author} {\bibfnamefont {Masahiro}\ \bibnamefont {Kawasaki}}, \bibinfo {author} {\bibfnamefont {Tsutomu~T.}\ \bibnamefont {Yanagida}}, \ and\ \bibinfo {author} {\bibfnamefont {Kazuyoshi}\ \bibnamefont {Yoshino}},\ }\bibfield  {title} {\enquote {\bibinfo {title} {{Domain wall and isocurvature perturbation problems in axion models}},}\ }\href {\doibase 10.1088/1475-7516/2013/11/030} {\bibfield  {journal} {\bibinfo  {journal} {JCAP}\ }\textbf {\bibinfo {volume} {11}},\ \bibinfo {pages} {030} (\bibinfo {year} {2013})},\ \Eprint {http://arxiv.org/abs/1305.5338} {arXiv:1305.5338 [hep-ph]} \BibitemShut {NoStop}%
\bibitem [{\citenamefont {Choi}\ \emph {et~al.}(2014)\citenamefont {Choi}, \citenamefont {Jeong},\ and\ \citenamefont {Seo}}]{Choi:2014uaa}%
  \BibitemOpen
  \bibfield  {author} {\bibinfo {author} {\bibfnamefont {Kiwoon}\ \bibnamefont {Choi}}, \bibinfo {author} {\bibfnamefont {Kwang~Sik}\ \bibnamefont {Jeong}}, \ and\ \bibinfo {author} {\bibfnamefont {Min-Seok}\ \bibnamefont {Seo}},\ }\bibfield  {title} {\enquote {\bibinfo {title} {{String theoretic QCD axions in the light of PLANCK and BICEP2}},}\ }\href {\doibase 10.1007/JHEP07(2014)092} {\bibfield  {journal} {\bibinfo  {journal} {JHEP}\ }\textbf {\bibinfo {volume} {07}},\ \bibinfo {pages} {092} (\bibinfo {year} {2014})},\ \Eprint {http://arxiv.org/abs/1404.3880} {arXiv:1404.3880 [hep-th]} \BibitemShut {NoStop}%
\bibitem [{\citenamefont {Chun}(2014)}]{Chun:2014xva}%
  \BibitemOpen
  \bibfield  {author} {\bibinfo {author} {\bibfnamefont {Eung~Jin}\ \bibnamefont {Chun}},\ }\bibfield  {title} {\enquote {\bibinfo {title} {{Axion Dark Matter with High-Scale Inflation}},}\ }\href {\doibase 10.1016/j.physletb.2014.06.017} {\bibfield  {journal} {\bibinfo  {journal} {Phys. Lett. B}\ }\textbf {\bibinfo {volume} {735}},\ \bibinfo {pages} {164--167} (\bibinfo {year} {2014})},\ \Eprint {http://arxiv.org/abs/1404.4284} {arXiv:1404.4284 [hep-ph]} \BibitemShut {NoStop}%
\bibitem [{\citenamefont {Harigaya}\ \emph {et~al.}(2015)\citenamefont {Harigaya}, \citenamefont {Ibe}, \citenamefont {Kawasaki},\ and\ \citenamefont {Yanagida}}]{Harigaya:2015hha}%
  \BibitemOpen
  \bibfield  {author} {\bibinfo {author} {\bibfnamefont {Keisuke}\ \bibnamefont {Harigaya}}, \bibinfo {author} {\bibfnamefont {Masahiro}\ \bibnamefont {Ibe}}, \bibinfo {author} {\bibfnamefont {Masahiro}\ \bibnamefont {Kawasaki}}, \ and\ \bibinfo {author} {\bibfnamefont {Tsutomu~T.}\ \bibnamefont {Yanagida}},\ }\bibfield  {title} {\enquote {\bibinfo {title} {{Dynamics of Peccei-Quinn Breaking Field after Inflation and Axion Isocurvature Perturbations}},}\ }\href {\doibase 10.1088/1475-7516/2015/11/003} {\bibfield  {journal} {\bibinfo  {journal} {JCAP}\ }\textbf {\bibinfo {volume} {11}},\ \bibinfo {pages} {003} (\bibinfo {year} {2015})},\ \Eprint {http://arxiv.org/abs/1507.00119} {arXiv:1507.00119 [hep-ph]} \BibitemShut {NoStop}%
\bibitem [{\citenamefont {Kawasaki}\ and\ \citenamefont {Sonomoto}(2018)}]{Kawasaki:2017kkr}%
  \BibitemOpen
  \bibfield  {author} {\bibinfo {author} {\bibfnamefont {Masahiro}\ \bibnamefont {Kawasaki}}\ and\ \bibinfo {author} {\bibfnamefont {Eisuke}\ \bibnamefont {Sonomoto}},\ }\bibfield  {title} {\enquote {\bibinfo {title} {{Domain wall and isocurvature perturbation problems in a supersymmetric axion model}},}\ }\href {\doibase 10.1103/PhysRevD.97.083507} {\bibfield  {journal} {\bibinfo  {journal} {Phys. Rev. D}\ }\textbf {\bibinfo {volume} {97}},\ \bibinfo {pages} {083507} (\bibinfo {year} {2018})},\ \Eprint {http://arxiv.org/abs/1710.07269} {arXiv:1710.07269 [hep-ph]} \BibitemShut {NoStop}%
\bibitem [{\citenamefont {Kawasaki}\ \emph {et~al.}(2018{\natexlab{b}})\citenamefont {Kawasaki}, \citenamefont {Sonomoto},\ and\ \citenamefont {Yanagida}}]{Kawasaki:2018qwp}%
  \BibitemOpen
  \bibfield  {author} {\bibinfo {author} {\bibfnamefont {Masahiro}\ \bibnamefont {Kawasaki}}, \bibinfo {author} {\bibfnamefont {Eisuke}\ \bibnamefont {Sonomoto}}, \ and\ \bibinfo {author} {\bibfnamefont {Tsutomu~T.}\ \bibnamefont {Yanagida}},\ }\bibfield  {title} {\enquote {\bibinfo {title} {{Cosmologically allowed regions for the axion decay constant $F_a$}},}\ }\href {\doibase 10.1016/j.physletb.2018.05.014} {\bibfield  {journal} {\bibinfo  {journal} {Phys. Lett. B}\ }\textbf {\bibinfo {volume} {782}},\ \bibinfo {pages} {181--184} (\bibinfo {year} {2018}{\natexlab{b}})},\ \Eprint {http://arxiv.org/abs/1801.07409} {arXiv:1801.07409 [hep-ph]} \BibitemShut {NoStop}%
\bibitem [{\citenamefont {Koz{\'o}w}\ and\ \citenamefont {Olechowski}(2023)}]{Kozow:2022whq}%
  \BibitemOpen
  \bibfield  {author} {\bibinfo {author} {\bibfnamefont {P.}~\bibnamefont {Koz{\'o}w}}\ and\ \bibinfo {author} {\bibfnamefont {M.}~\bibnamefont {Olechowski}},\ }\bibfield  {title} {\enquote {\bibinfo {title} {{Early universe dynamics of PQ field with very small self-coupling and its implications for axion dark matter}},}\ }\href {\doibase 10.1088/1475-7516/2023/06/043} {\bibfield  {journal} {\bibinfo  {journal} {JCAP}\ }\textbf {\bibinfo {volume} {06}},\ \bibinfo {pages} {043} (\bibinfo {year} {2023})},\ \Eprint {http://arxiv.org/abs/2212.03518} {arXiv:2212.03518 [hep-ph]} \BibitemShut {NoStop}%
\bibitem [{\citenamefont {Graham}\ and\ \citenamefont {Racco}(2025)}]{Graham:2025iwx}%
  \BibitemOpen
  \bibfield  {author} {\bibinfo {author} {\bibfnamefont {Peter~W.}\ \bibnamefont {Graham}}\ and\ \bibinfo {author} {\bibfnamefont {Davide}\ \bibnamefont {Racco}},\ }\bibfield  {title} {\enquote {\bibinfo {title} {{Revisiting isocurvature bounds on the minimal QCD axion}},}\ }\href {\doibase 10.1007/JHEP12(2025)028} {\bibfield  {journal} {\bibinfo  {journal} {JHEP}\ }\textbf {\bibinfo {volume} {12}},\ \bibinfo {pages} {028} (\bibinfo {year} {2025})},\ \Eprint {http://arxiv.org/abs/2506.03348} {arXiv:2506.03348 [hep-ph]} \BibitemShut {NoStop}%
\bibitem [{\citenamefont {Lyu}\ and\ \citenamefont {Sinha}(2026)}]{Lyu:2026rwo}%
  \BibitemOpen
  \bibfield  {author} {\bibinfo {author} {\bibfnamefont {Kun-Feng}\ \bibnamefont {Lyu}}\ and\ \bibinfo {author} {\bibfnamefont {Kuver}\ \bibnamefont {Sinha}},\ }\bibfield  {title} {\enquote {\bibinfo {title} {{A Stepping Stone Solution to the QCD Axion Isocurvature Problem}},}\ }\href@noop {} {\  (\bibinfo {year} {2026})},\ \Eprint {http://arxiv.org/abs/2609.28840} {arXiv:2609.28840 [hep-ph]} \BibitemShut {NoStop}%
\bibitem [{\citenamefont {Kasuya}\ and\ \citenamefont {Kawasaki}(2009)}]{Kasuya:2009up}%
  \BibitemOpen
  \bibfield  {author} {\bibinfo {author} {\bibfnamefont {Shinta}\ \bibnamefont {Kasuya}}\ and\ \bibinfo {author} {\bibfnamefont {Masahiro}\ \bibnamefont {Kawasaki}},\ }\bibfield  {title} {\enquote {\bibinfo {title} {{Axion isocurvature fluctuations with extremely blue spectrum}},}\ }\href {\doibase 10.1103/PhysRevD.80.023516} {\bibfield  {journal} {\bibinfo  {journal} {Phys. Rev. D}\ }\textbf {\bibinfo {volume} {80}},\ \bibinfo {pages} {023516} (\bibinfo {year} {2009})},\ \Eprint {http://arxiv.org/abs/0904.3800} {arXiv:0904.3800 [astro-ph.CO]} \BibitemShut {NoStop}%
\bibitem [{\citenamefont {Tadepalli}(2026)}]{Tadepalli:2026mdc}%
  \BibitemOpen
  \bibfield  {author} {\bibinfo {author} {\bibfnamefont {Sai~Chaitanya}\ \bibnamefont {Tadepalli}},\ }\bibfield  {title} {\enquote {\bibinfo {title} {{Geometric suppression of CMB isocurvature and a blue-tilted spectrum}},}\ }\href {\doibase 10.1103/fpd7-xdhl} {\bibfield  {journal} {\bibinfo  {journal} {Phys. Rev. D}\ }\textbf {\bibinfo {volume} {114}},\ \bibinfo {pages} {023550} (\bibinfo {year} {2026})},\ \Eprint {http://arxiv.org/abs/2601.22221} {arXiv:2601.22221 [hep-ph]} \BibitemShut {NoStop}%
\bibitem [{\citenamefont {Folkerts}\ \emph {et~al.}(2014)\citenamefont {Folkerts}, \citenamefont {Germani},\ and\ \citenamefont {Redondo}}]{Folkerts:2013tua}%
  \BibitemOpen
  \bibfield  {author} {\bibinfo {author} {\bibfnamefont {Sarah}\ \bibnamefont {Folkerts}}, \bibinfo {author} {\bibfnamefont {Cristiano}\ \bibnamefont {Germani}}, \ and\ \bibinfo {author} {\bibfnamefont {Javier}\ \bibnamefont {Redondo}},\ }\bibfield  {title} {\enquote {\bibinfo {title} {{Axion Dark Matter and Planck favor non-minimal couplings to gravity}},}\ }\href {\doibase 10.1016/j.physletb.2013.12.026} {\bibfield  {journal} {\bibinfo  {journal} {Phys. Lett. B}\ }\textbf {\bibinfo {volume} {728}},\ \bibinfo {pages} {532--536} (\bibinfo {year} {2014})},\ \Eprint {http://arxiv.org/abs/1304.7270} {arXiv:1304.7270 [hep-ph]} \BibitemShut {NoStop}%
\bibitem [{\citenamefont {Fairbairn}\ \emph {et~al.}(2015)\citenamefont {Fairbairn}, \citenamefont {Hogan},\ and\ \citenamefont {Marsh}}]{Fairbairn:2014zta}%
  \BibitemOpen
  \bibfield  {author} {\bibinfo {author} {\bibfnamefont {Malcolm}\ \bibnamefont {Fairbairn}}, \bibinfo {author} {\bibfnamefont {Robert}\ \bibnamefont {Hogan}}, \ and\ \bibinfo {author} {\bibfnamefont {David J.~E.}\ \bibnamefont {Marsh}},\ }\bibfield  {title} {\enquote {\bibinfo {title} {{Unifying inflation and dark matter with the Peccei-Quinn field: observable axions and observable tensors}},}\ }\href {\doibase 10.1103/PhysRevD.91.023509} {\bibfield  {journal} {\bibinfo  {journal} {Phys. Rev. D}\ }\textbf {\bibinfo {volume} {91}},\ \bibinfo {pages} {023509} (\bibinfo {year} {2015})},\ \Eprint {http://arxiv.org/abs/1410.1752} {arXiv:1410.1752 [hep-ph]} \BibitemShut {NoStop}%
\bibitem [{\citenamefont {Belokon}\ and\ \citenamefont {Tokareva}(2023)}]{Belokon:2022pqf}%
  \BibitemOpen
  \bibfield  {author} {\bibinfo {author} {\bibfnamefont {Aleksandr~I.}\ \bibnamefont {Belokon}}\ and\ \bibinfo {author} {\bibfnamefont {Anna}\ \bibnamefont {Tokareva}},\ }\bibfield  {title} {\enquote {\bibinfo {title} {{Higgs-dilaton model revisited: Can a dilaton act as a QCD axion?}}}\ }\href {\doibase 10.1103/PhysRevD.107.123503} {\bibfield  {journal} {\bibinfo  {journal} {Phys. Rev. D}\ }\textbf {\bibinfo {volume} {107}},\ \bibinfo {pages} {123503} (\bibinfo {year} {2023})},\ \Eprint {http://arxiv.org/abs/2212.06739} {arXiv:2212.06739 [hep-ph]} \BibitemShut {NoStop}%
\bibitem [{\citenamefont {Rigouzzo}\ and\ \citenamefont {Zell}(2026{\natexlab{a}})}]{Rigouzzo:2025ycb}%
  \BibitemOpen
  \bibfield  {author} {\bibinfo {author} {\bibfnamefont {Claire}\ \bibnamefont {Rigouzzo}}\ and\ \bibinfo {author} {\bibfnamefont {Sebastian}\ \bibnamefont {Zell}},\ }\bibfield  {title} {\enquote {\bibinfo {title} {{Nonminimal couplings to gravity and axion isocurvature bounds}},}\ }\href {\doibase 10.1103/ctll-ggr6} {\bibfield  {journal} {\bibinfo  {journal} {Phys. Rev. D}\ }\textbf {\bibinfo {volume} {113}},\ \bibinfo {pages} {123502} (\bibinfo {year} {2026}{\natexlab{a}})},\ \Eprint {http://arxiv.org/abs/2512.16754} {arXiv:2512.16754 [hep-ph]} \BibitemShut {NoStop}%
\bibitem [{\citenamefont {De~Angelis}\ and\ \citenamefont {Rubio}(2026)}]{DeAngelis:2026suo}%
  \BibitemOpen
  \bibfield  {author} {\bibinfo {author} {\bibfnamefont {Mariaveronica}\ \bibnamefont {De~Angelis}}\ and\ \bibinfo {author} {\bibfnamefont {Javier}\ \bibnamefont {Rubio}},\ }\bibfield  {title} {\enquote {\bibinfo {title} {{Breaking the axion abundance-isocurvature relation: Scale invariance and high-scale inflation}},}\ }\href@noop {} {\  (\bibinfo {year} {2026})},\ \Eprint {http://arxiv.org/abs/2610.24070} {arXiv:2610.24070 [hep-ph]} \BibitemShut {NoStop}%
\bibitem [{\citenamefont {McDonald}(2026)}]{McDonald:2026pbf}%
  \BibitemOpen
  \bibfield  {author} {\bibinfo {author} {\bibfnamefont {J.}~\bibnamefont {McDonald}},\ }\bibfield  {title} {\enquote {\bibinfo {title} {{Conventional and Unitarity-Conserving Peccei-Quinn Inflation Models and ACT}},}\ }\href@noop {} {\  (\bibinfo {year} {2026})},\ \Eprint {http://arxiv.org/abs/2603.29780} {arXiv:2603.29780 [hep-ph]} \BibitemShut {NoStop}%
\bibitem [{\citenamefont {Nakayama}\ and\ \citenamefont {Takimoto}(2015)}]{Nakayama:2015pba}%
  \BibitemOpen
  \bibfield  {author} {\bibinfo {author} {\bibfnamefont {Kazunori}\ \bibnamefont {Nakayama}}\ and\ \bibinfo {author} {\bibfnamefont {Masahiro}\ \bibnamefont {Takimoto}},\ }\bibfield  {title} {\enquote {\bibinfo {title} {{Higgs inflation and suppression of axion isocurvature perturbation}},}\ }\href {\doibase 10.1016/j.physletb.2015.07.001} {\bibfield  {journal} {\bibinfo  {journal} {Phys. Lett. B}\ }\textbf {\bibinfo {volume} {748}},\ \bibinfo {pages} {108--112} (\bibinfo {year} {2015})},\ \Eprint {http://arxiv.org/abs/1505.02119} {arXiv:1505.02119 [hep-ph]} \BibitemShut {NoStop}%
\bibitem [{\citenamefont {Ibe}\ \emph {et~al.}(2020)\citenamefont {Ibe}, \citenamefont {Kobayashi}, \citenamefont {Suzuki},\ and\ \citenamefont {Yanagida}}]{Ibe:2019yew}%
  \BibitemOpen
  \bibfield  {author} {\bibinfo {author} {\bibfnamefont {Masahiro}\ \bibnamefont {Ibe}}, \bibinfo {author} {\bibfnamefont {Shin}\ \bibnamefont {Kobayashi}}, \bibinfo {author} {\bibfnamefont {Motoo}\ \bibnamefont {Suzuki}}, \ and\ \bibinfo {author} {\bibfnamefont {Tsutomu~T.}\ \bibnamefont {Yanagida}},\ }\bibfield  {title} {\enquote {\bibinfo {title} {{Dynamical solution to the axion domain wall problem}},}\ }\href {\doibase 10.1103/PhysRevD.101.035029} {\bibfield  {journal} {\bibinfo  {journal} {Phys. Rev. D}\ }\textbf {\bibinfo {volume} {101}},\ \bibinfo {pages} {035029} (\bibinfo {year} {2020})},\ \Eprint {http://arxiv.org/abs/1909.01604} {arXiv:1909.01604 [hep-ph]} \BibitemShut {NoStop}%
\bibitem [{\citenamefont {Nakagawa}\ \emph {et~al.}(2026)\citenamefont {Nakagawa}, \citenamefont {Nakai}, \citenamefont {Qiu}, \citenamefont {Wang},\ and\ \citenamefont {Wang}}]{Nakagawa:2025suc}%
  \BibitemOpen
  \bibfield  {author} {\bibinfo {author} {\bibfnamefont {Shota}\ \bibnamefont {Nakagawa}}, \bibinfo {author} {\bibfnamefont {Yuichiro}\ \bibnamefont {Nakai}}, \bibinfo {author} {\bibfnamefont {Yu-Cheng}\ \bibnamefont {Qiu}}, \bibinfo {author} {\bibfnamefont {Lingyun}\ \bibnamefont {Wang}}, \ and\ \bibinfo {author} {\bibfnamefont {Yaoduo}\ \bibnamefont {Wang}},\ }\bibfield  {title} {\enquote {\bibinfo {title} {{High reheating temperature without axion domain walls}},}\ }\href {\doibase 10.1016/j.physletb.2026.140177} {\bibfield  {journal} {\bibinfo  {journal} {Phys. Lett. B}\ }\textbf {\bibinfo {volume} {873}},\ \bibinfo {pages} {140177} (\bibinfo {year} {2026})},\ \Eprint {http://arxiv.org/abs/2509.24812} {arXiv:2509.24812 [hep-ph]} \BibitemShut {NoStop}%
\bibitem [{\citenamefont {Choi}\ and\ \citenamefont {Gherghetta}(2026)}]{Choi:2026tup}%
  \BibitemOpen
  \bibfield  {author} {\bibinfo {author} {\bibfnamefont {Gongjun}\ \bibnamefont {Choi}}\ and\ \bibinfo {author} {\bibfnamefont {Tony}\ \bibnamefont {Gherghetta}},\ }\bibfield  {title} {\enquote {\bibinfo {title} {{Suppressing Extra-Dimensional Axion Isocurvature Dynamically}},}\ }\href@noop {} {\  (\bibinfo {year} {2026})},\ \Eprint {http://arxiv.org/abs/2607.09969} {arXiv:2607.09969 [hep-ph]} \BibitemShut {NoStop}%
\bibitem [{\citenamefont {Kearney}\ \emph {et~al.}(2016)\citenamefont {Kearney}, \citenamefont {Orlofsky},\ and\ \citenamefont {Pierce}}]{Kearney:2016vqw}%
  \BibitemOpen
  \bibfield  {author} {\bibinfo {author} {\bibfnamefont {John}\ \bibnamefont {Kearney}}, \bibinfo {author} {\bibfnamefont {Nicholas}\ \bibnamefont {Orlofsky}}, \ and\ \bibinfo {author} {\bibfnamefont {Aaron}\ \bibnamefont {Pierce}},\ }\bibfield  {title} {\enquote {\bibinfo {title} {{High-Scale Axions without Isocurvature from Inflationary Dynamics}},}\ }\href {\doibase 10.1103/PhysRevD.93.095026} {\bibfield  {journal} {\bibinfo  {journal} {Phys. Rev. D}\ }\textbf {\bibinfo {volume} {93}},\ \bibinfo {pages} {095026} (\bibinfo {year} {2016})},\ \Eprint {http://arxiv.org/abs/1601.03049} {arXiv:1601.03049 [hep-ph]} \BibitemShut {NoStop}%
\bibitem [{\citenamefont {Kawasaki}\ \emph {et~al.}(2026)\citenamefont {Kawasaki}, \citenamefont {Sheng},\ and\ \citenamefont {Yanagida}}]{Kawasaki:2026jen}%
  \BibitemOpen
  \bibfield  {author} {\bibinfo {author} {\bibfnamefont {Masahiro}\ \bibnamefont {Kawasaki}}, \bibinfo {author} {\bibfnamefont {Jie}\ \bibnamefont {Sheng}}, \ and\ \bibinfo {author} {\bibfnamefont {Tsutomu~T.}\ \bibnamefont {Yanagida}},\ }\bibfield  {title} {\enquote {\bibinfo {title} {{High-Quality Axion Dark Matter without Isocurvature Problem}},}\ }\href@noop {} {\  (\bibinfo {year} {2026})},\ \Eprint {http://arxiv.org/abs/2605.29370} {arXiv:2605.29370 [hep-ph]} \BibitemShut {NoStop}%
\bibitem [{\citenamefont {Choi}\ \emph {et~al.}(2015)\citenamefont {Choi}, \citenamefont {Chun}, \citenamefont {Im},\ and\ \citenamefont {Jeong}}]{Choi:2015zra}%
  \BibitemOpen
  \bibfield  {author} {\bibinfo {author} {\bibfnamefont {Kiwoon}\ \bibnamefont {Choi}}, \bibinfo {author} {\bibfnamefont {Eung~Jin}\ \bibnamefont {Chun}}, \bibinfo {author} {\bibfnamefont {Sang~Hui}\ \bibnamefont {Im}}, \ and\ \bibinfo {author} {\bibfnamefont {Kwang~Sik}\ \bibnamefont {Jeong}},\ }\bibfield  {title} {\enquote {\bibinfo {title} {{Diluting the inflationary axion fluctuation by a stronger QCD in the early Universe}},}\ }\href {\doibase 10.1016/j.physletb.2015.08.041} {\bibfield  {journal} {\bibinfo  {journal} {Phys. Lett. B}\ }\textbf {\bibinfo {volume} {750}},\ \bibinfo {pages} {26--30} (\bibinfo {year} {2015})},\ \Eprint {http://arxiv.org/abs/1505.00306} {arXiv:1505.00306 [hep-ph]} \BibitemShut {NoStop}%
\bibitem [{\citenamefont {Kawasaki}\ and\ \citenamefont {Nakayama}(2008)}]{Kawasaki:2008jc}%
  \BibitemOpen
  \bibfield  {author} {\bibinfo {author} {\bibfnamefont {Masahiro}\ \bibnamefont {Kawasaki}}\ and\ \bibinfo {author} {\bibfnamefont {Kazunori}\ \bibnamefont {Nakayama}},\ }\bibfield  {title} {\enquote {\bibinfo {title} {{Solving Cosmological Problems of Supersymmetric Axion Models in Inflationary Universe}},}\ }\href {\doibase 10.1103/PhysRevD.77.123524} {\bibfield  {journal} {\bibinfo  {journal} {Phys. Rev. D}\ }\textbf {\bibinfo {volume} {77}},\ \bibinfo {pages} {123524} (\bibinfo {year} {2008})},\ \Eprint {http://arxiv.org/abs/0802.2487} {arXiv:0802.2487 [hep-ph]} \BibitemShut {NoStop}%
\bibitem [{\citenamefont {Kawasaki}\ \emph {et~al.}(2016{\natexlab{b}})\citenamefont {Kawasaki}, \citenamefont {Yanagida},\ and\ \citenamefont {Yokozaki}}]{Kawasaki:2015pva}%
  \BibitemOpen
  \bibfield  {author} {\bibinfo {author} {\bibfnamefont {Masahiro}\ \bibnamefont {Kawasaki}}, \bibinfo {author} {\bibfnamefont {Tsutomu~T.}\ \bibnamefont {Yanagida}}, \ and\ \bibinfo {author} {\bibfnamefont {Norimi}\ \bibnamefont {Yokozaki}},\ }\bibfield  {title} {\enquote {\bibinfo {title} {{Cosmological problems of the string axion alleviated by high scale SUSY of $m_{3/2}\simeq 10${\textendash}$100$~TeV}},}\ }\href {\doibase 10.1016/j.physletb.2015.12.043} {\bibfield  {journal} {\bibinfo  {journal} {Phys. Lett. B}\ }\textbf {\bibinfo {volume} {753}},\ \bibinfo {pages} {389--394} (\bibinfo {year} {2016}{\natexlab{b}})},\ \Eprint {http://arxiv.org/abs/1510.04171} {arXiv:1510.04171 [hep-ph]} \BibitemShut {NoStop}%
\bibitem [{\citenamefont {Kitajima}\ and\ \citenamefont {Takahashi}(2015)}]{Kitajima:2014xla}%
  \BibitemOpen
  \bibfield  {author} {\bibinfo {author} {\bibfnamefont {Naoya}\ \bibnamefont {Kitajima}}\ and\ \bibinfo {author} {\bibfnamefont {Fuminobu}\ \bibnamefont {Takahashi}},\ }\bibfield  {title} {\enquote {\bibinfo {title} {{Resonant conversions of QCD axions into hidden axions and suppressed isocurvature perturbations}},}\ }\href {\doibase 10.1088/1475-7516/2015/01/032} {\bibfield  {journal} {\bibinfo  {journal} {JCAP}\ }\textbf {\bibinfo {volume} {01}},\ \bibinfo {pages} {032} (\bibinfo {year} {2015})},\ \Eprint {http://arxiv.org/abs/1411.2011} {arXiv:1411.2011 [hep-ph]} \BibitemShut {NoStop}%
\bibitem [{\citenamefont {Agrawal}\ \emph {et~al.}(2018)\citenamefont {Agrawal}, \citenamefont {Marques-Tavares},\ and\ \citenamefont {Xue}}]{Agrawal:2017eqm}%
  \BibitemOpen
  \bibfield  {author} {\bibinfo {author} {\bibfnamefont {Prateek}\ \bibnamefont {Agrawal}}, \bibinfo {author} {\bibfnamefont {Gustavo}\ \bibnamefont {Marques-Tavares}}, \ and\ \bibinfo {author} {\bibfnamefont {Wei}\ \bibnamefont {Xue}},\ }\bibfield  {title} {\enquote {\bibinfo {title} {{Opening up the QCD axion window}},}\ }\href {\doibase 10.1007/JHEP03(2018)049} {\bibfield  {journal} {\bibinfo  {journal} {JHEP}\ }\textbf {\bibinfo {volume} {03}},\ \bibinfo {pages} {049} (\bibinfo {year} {2018})},\ \Eprint {http://arxiv.org/abs/1708.05008} {arXiv:1708.05008 [hep-ph]} \BibitemShut {NoStop}%
\bibitem [{\citenamefont {Choi}\ \emph {et~al.}(2023)\citenamefont {Choi}, \citenamefont {Im}, \citenamefont {Kim},\ and\ \citenamefont {Seong}}]{Choi:2022nlt}%
  \BibitemOpen
  \bibfield  {author} {\bibinfo {author} {\bibfnamefont {Kiwoon}\ \bibnamefont {Choi}}, \bibinfo {author} {\bibfnamefont {Sang~Hui}\ \bibnamefont {Im}}, \bibinfo {author} {\bibfnamefont {Hee~Jung}\ \bibnamefont {Kim}}, \ and\ \bibinfo {author} {\bibfnamefont {Hyeonseok}\ \bibnamefont {Seong}},\ }\bibfield  {title} {\enquote {\bibinfo {title} {{Axion dark matter with thermal friction}},}\ }\href {\doibase 10.1007/JHEP02(2023)180} {\bibfield  {journal} {\bibinfo  {journal} {JHEP}\ }\textbf {\bibinfo {volume} {02}},\ \bibinfo {pages} {180} (\bibinfo {year} {2023})},\ \Eprint {http://arxiv.org/abs/2206.01462} {arXiv:2206.01462 [hep-ph]} \BibitemShut {NoStop}%
\bibitem [{\citenamefont {Choi}\ \emph {et~al.}(1997)\citenamefont {Choi}, \citenamefont {Kim},\ and\ \citenamefont {Kim}}]{Choi:1996fs}%
  \BibitemOpen
  \bibfield  {author} {\bibinfo {author} {\bibfnamefont {Kiwoon}\ \bibnamefont {Choi}}, \bibinfo {author} {\bibfnamefont {Hang~Bae}\ \bibnamefont {Kim}}, \ and\ \bibinfo {author} {\bibfnamefont {Jihn~E.}\ \bibnamefont {Kim}},\ }\bibfield  {title} {\enquote {\bibinfo {title} {{Axion cosmology with a stronger QCD in the early universe}},}\ }\href {\doibase 10.1016/S0550-3213(97)00066-7} {\bibfield  {journal} {\bibinfo  {journal} {Nucl. Phys. B}\ }\textbf {\bibinfo {volume} {490}},\ \bibinfo {pages} {349--364} (\bibinfo {year} {1997})},\ \Eprint {http://arxiv.org/abs/hep-ph/9606372} {arXiv:hep-ph/9606372} \BibitemShut {NoStop}%
\bibitem [{\citenamefont {Kobayashi}\ and\ \citenamefont {Takahashi}(2016)}]{Kobayashi:2016qld}%
  \BibitemOpen
  \bibfield  {author} {\bibinfo {author} {\bibfnamefont {Takeshi}\ \bibnamefont {Kobayashi}}\ and\ \bibinfo {author} {\bibfnamefont {Fuminobu}\ \bibnamefont {Takahashi}},\ }\bibfield  {title} {\enquote {\bibinfo {title} {{Cosmological Perturbations of Axion with a Dynamical Decay Constant}},}\ }\href {\doibase 10.1088/1475-7516/2016/08/056} {\bibfield  {journal} {\bibinfo  {journal} {JCAP}\ }\textbf {\bibinfo {volume} {08}},\ \bibinfo {pages} {056} (\bibinfo {year} {2016})},\ \Eprint {http://arxiv.org/abs/1607.04294} {arXiv:1607.04294 [hep-ph]} \BibitemShut {NoStop}%
\bibitem [{\citenamefont {Kitajima}\ \emph {et~al.}(2018)\citenamefont {Kitajima}, \citenamefont {Sekiguchi},\ and\ \citenamefont {Takahashi}}]{Kitajima:2017peg}%
  \BibitemOpen
  \bibfield  {author} {\bibinfo {author} {\bibfnamefont {Naoya}\ \bibnamefont {Kitajima}}, \bibinfo {author} {\bibfnamefont {Toyokazu}\ \bibnamefont {Sekiguchi}}, \ and\ \bibinfo {author} {\bibfnamefont {Fuminobu}\ \bibnamefont {Takahashi}},\ }\bibfield  {title} {\enquote {\bibinfo {title} {{Cosmological abundance of the QCD axion coupled to hidden photons}},}\ }\href {\doibase 10.1016/j.physletb.2018.04.024} {\bibfield  {journal} {\bibinfo  {journal} {Phys. Lett. B}\ }\textbf {\bibinfo {volume} {781}},\ \bibinfo {pages} {684--687} (\bibinfo {year} {2018})},\ \Eprint {http://arxiv.org/abs/1711.06590} {arXiv:1711.06590 [hep-ph]} \BibitemShut {NoStop}%
\bibitem [{\citenamefont {Ballesteros}\ \emph {et~al.}(2021)\citenamefont {Ballesteros}, \citenamefont {Ringwald}, \citenamefont {Tamarit},\ and\ \citenamefont {Welling}}]{Ballesteros:2021bee}%
  \BibitemOpen
  \bibfield  {author} {\bibinfo {author} {\bibfnamefont {Guillermo}\ \bibnamefont {Ballesteros}}, \bibinfo {author} {\bibfnamefont {Andreas}\ \bibnamefont {Ringwald}}, \bibinfo {author} {\bibfnamefont {Carlos}\ \bibnamefont {Tamarit}}, \ and\ \bibinfo {author} {\bibfnamefont {Yvette}\ \bibnamefont {Welling}},\ }\bibfield  {title} {\enquote {\bibinfo {title} {{Revisiting isocurvature bounds in models unifying the axion with the inflaton}},}\ }\href {\doibase 10.1088/1475-7516/2021/09/036} {\bibfield  {journal} {\bibinfo  {journal} {JCAP}\ }\textbf {\bibinfo {volume} {09}},\ \bibinfo {pages} {036} (\bibinfo {year} {2021})},\ \Eprint {http://arxiv.org/abs/2104.13847} {arXiv:2104.13847 [hep-ph]} \BibitemShut {NoStop}%
\bibitem [{\citenamefont {Dal~Cin}\ and\ \citenamefont {Kobayashi}(2023)}]{DalCin:2023uai}%
  \BibitemOpen
  \bibfield  {author} {\bibinfo {author} {\bibfnamefont {Davide}\ \bibnamefont {Dal~Cin}}\ and\ \bibinfo {author} {\bibfnamefont {Takeshi}\ \bibnamefont {Kobayashi}},\ }\bibfield  {title} {\enquote {\bibinfo {title} {{Ultraviolet sensitivity of Peccei-Quinn inflation}},}\ }\href {\doibase 10.1103/PhysRevD.108.063530} {\bibfield  {journal} {\bibinfo  {journal} {Phys. Rev. D}\ }\textbf {\bibinfo {volume} {108}},\ \bibinfo {pages} {063530} (\bibinfo {year} {2023})},\ \Eprint {http://arxiv.org/abs/2305.18524} {arXiv:2305.18524 [hep-ph]} \BibitemShut {NoStop}%
\bibitem [{\citenamefont {Rigouzzo}\ and\ \citenamefont {Zell}(2026{\natexlab{b}})}]{Rigouzzo:2025hza}%
  \BibitemOpen
  \bibfield  {author} {\bibinfo {author} {\bibfnamefont {Claire}\ \bibnamefont {Rigouzzo}}\ and\ \bibinfo {author} {\bibfnamefont {Sebastian}\ \bibnamefont {Zell}},\ }\bibfield  {title} {\enquote {\bibinfo {title} {{No dark matter axion during minimal Higgs inflation}},}\ }\href {\doibase 10.1103/369q-dxtt} {\bibfield  {journal} {\bibinfo  {journal} {Phys. Rev. D}\ }\textbf {\bibinfo {volume} {113}},\ \bibinfo {pages} {L121301} (\bibinfo {year} {2026}{\natexlab{b}})},\ \Eprint {http://arxiv.org/abs/2504.02952} {arXiv:2504.02952 [hep-ph]} \BibitemShut {NoStop}%
\bibitem [{\citenamefont {Bagherian}\ \emph {et~al.}(2026)\citenamefont {Bagherian}, \citenamefont {Reece}, \citenamefont {Wang},\ and\ \citenamefont {Xiao}}]{Bagherian:2026jxz}%
  \BibitemOpen
  \bibfield  {author} {\bibinfo {author} {\bibfnamefont {Hengameh}\ \bibnamefont {Bagherian}}, \bibinfo {author} {\bibfnamefont {Matthew}\ \bibnamefont {Reece}}, \bibinfo {author} {\bibfnamefont {Lian-Tao}\ \bibnamefont {Wang}}, \ and\ \bibinfo {author} {\bibfnamefont {Huangyu}\ \bibnamefont {Xiao}},\ }\bibfield  {title} {\enquote {\bibinfo {title} {{A Natural Dark Matter-Dark Energy Interaction from Axion-Monopole Dynamics}},}\ }\href@noop {} {\  (\bibinfo {year} {2026})},\ \Eprint {http://arxiv.org/abs/2610.27059} {arXiv:2610.27059 [hep-ph]} \BibitemShut {NoStop}%
\bibitem [{\citenamefont {Erickcek}\ and\ \citenamefont {Sigurdson}(2011)}]{Erickcek:2011us}%
  \BibitemOpen
  \bibfield  {author} {\bibinfo {author} {\bibfnamefont {Adrienne~L.}\ \bibnamefont {Erickcek}}\ and\ \bibinfo {author} {\bibfnamefont {Kris}\ \bibnamefont {Sigurdson}},\ }\bibfield  {title} {\enquote {\bibinfo {title} {{Reheating Effects in the Matter Power Spectrum and Implications for Substructure}},}\ }\href {\doibase 10.1103/PhysRevD.84.083503} {\bibfield  {journal} {\bibinfo  {journal} {Phys. Rev. D}\ }\textbf {\bibinfo {volume} {84}},\ \bibinfo {pages} {083503} (\bibinfo {year} {2011})},\ \Eprint {http://arxiv.org/abs/1106.0536} {arXiv:1106.0536 [astro-ph.CO]} \BibitemShut {NoStop}%
\bibitem [{\citenamefont {Barenboim}\ and\ \citenamefont {Rasero}(2014)}]{Barenboim:2013gya}%
  \BibitemOpen
  \bibfield  {author} {\bibinfo {author} {\bibfnamefont {Gabriela}\ \bibnamefont {Barenboim}}\ and\ \bibinfo {author} {\bibfnamefont {Javier}\ \bibnamefont {Rasero}},\ }\bibfield  {title} {\enquote {\bibinfo {title} {{Structure Formation during an early period of matter domination}},}\ }\href {\doibase 10.1007/JHEP04(2014)138} {\bibfield  {journal} {\bibinfo  {journal} {JHEP}\ }\textbf {\bibinfo {volume} {04}},\ \bibinfo {pages} {138} (\bibinfo {year} {2014})},\ \Eprint {http://arxiv.org/abs/1311.4034} {arXiv:1311.4034 [hep-ph]} \BibitemShut {NoStop}%
\bibitem [{\citenamefont {Fan}\ \emph {et~al.}(2014)\citenamefont {Fan}, \citenamefont {{\"O}zsoy},\ and\ \citenamefont {Watson}}]{Fan:2014zua}%
  \BibitemOpen
  \bibfield  {author} {\bibinfo {author} {\bibfnamefont {JiJi}\ \bibnamefont {Fan}}, \bibinfo {author} {\bibfnamefont {Ogan}\ \bibnamefont {{\"O}zsoy}}, \ and\ \bibinfo {author} {\bibfnamefont {Scott}\ \bibnamefont {Watson}},\ }\bibfield  {title} {\enquote {\bibinfo {title} {{Nonthermal histories and implications for structure formation}},}\ }\href {\doibase 10.1103/PhysRevD.90.043536} {\bibfield  {journal} {\bibinfo  {journal} {Phys. Rev. D}\ }\textbf {\bibinfo {volume} {90}},\ \bibinfo {pages} {043536} (\bibinfo {year} {2014})},\ \Eprint {http://arxiv.org/abs/1405.7373} {arXiv:1405.7373 [hep-ph]} \BibitemShut {NoStop}%
\bibitem [{\citenamefont {Nelson}\ and\ \citenamefont {Xiao}(2018)}]{Nelson:2018via}%
  \BibitemOpen
  \bibfield  {author} {\bibinfo {author} {\bibfnamefont {Ann~E.}\ \bibnamefont {Nelson}}\ and\ \bibinfo {author} {\bibfnamefont {Huangyu}\ \bibnamefont {Xiao}},\ }\bibfield  {title} {\enquote {\bibinfo {title} {{Axion Cosmology with Early Matter Domination}},}\ }\href {\doibase 10.1103/PhysRevD.98.063516} {\bibfield  {journal} {\bibinfo  {journal} {Phys. Rev. D}\ }\textbf {\bibinfo {volume} {98}},\ \bibinfo {pages} {063516} (\bibinfo {year} {2018})},\ \Eprint {http://arxiv.org/abs/1807.07176} {arXiv:1807.07176 [astro-ph.CO]} \BibitemShut {NoStop}%
\bibitem [{\citenamefont {Visinelli}\ and\ \citenamefont {Redondo}(2020)}]{Visinelli:2018wza}%
  \BibitemOpen
  \bibfield  {author} {\bibinfo {author} {\bibfnamefont {Luca}\ \bibnamefont {Visinelli}}\ and\ \bibinfo {author} {\bibfnamefont {Javier}\ \bibnamefont {Redondo}},\ }\bibfield  {title} {\enquote {\bibinfo {title} {{Axion Miniclusters in Modified Cosmological Histories}},}\ }\href {\doibase 10.1103/PhysRevD.101.023008} {\bibfield  {journal} {\bibinfo  {journal} {Phys. Rev. D}\ }\textbf {\bibinfo {volume} {101}},\ \bibinfo {pages} {023008} (\bibinfo {year} {2020})},\ \Eprint {http://arxiv.org/abs/1808.01879} {arXiv:1808.01879 [astro-ph.CO]} \BibitemShut {NoStop}%
\bibitem [{\citenamefont {Blinov}\ \emph {et~al.}(2020)\citenamefont {Blinov}, \citenamefont {Dolan},\ and\ \citenamefont {Draper}}]{Blinov:2019jqc}%
  \BibitemOpen
  \bibfield  {author} {\bibinfo {author} {\bibfnamefont {Nikita}\ \bibnamefont {Blinov}}, \bibinfo {author} {\bibfnamefont {Matthew~J.}\ \bibnamefont {Dolan}}, \ and\ \bibinfo {author} {\bibfnamefont {Patrick}\ \bibnamefont {Draper}},\ }\bibfield  {title} {\enquote {\bibinfo {title} {{Imprints of the Early Universe on Axion Dark Matter Substructure}},}\ }\href {\doibase 10.1103/PhysRevD.101.035002} {\bibfield  {journal} {\bibinfo  {journal} {Phys. Rev. D}\ }\textbf {\bibinfo {volume} {101}},\ \bibinfo {pages} {035002} (\bibinfo {year} {2020})},\ \Eprint {http://arxiv.org/abs/1911.07853} {arXiv:1911.07853 [astro-ph.CO]} \BibitemShut {NoStop}%
\bibitem [{\citenamefont {Hardy}\ \emph {et~al.}(2026)\citenamefont {Hardy}, \citenamefont {S{\'a}nchez~Gonz{\'a}lez}, \citenamefont {Stubbs},\ and\ \citenamefont {Tranchedone}}]{Hardy:2026mkp}%
  \BibitemOpen
  \bibfield  {author} {\bibinfo {author} {\bibfnamefont {Edward}\ \bibnamefont {Hardy}}, \bibinfo {author} {\bibfnamefont {Noelia}\ \bibnamefont {S{\'a}nchez~Gonz{\'a}lez}}, \bibinfo {author} {\bibfnamefont {Henry}\ \bibnamefont {Stubbs}}, \ and\ \bibinfo {author} {\bibfnamefont {Lorenzo}\ \bibnamefont {Tranchedone}},\ }\bibfield  {title} {\enquote {\bibinfo {title} {{Preinflationary QCD axion stars after moduli domination}},}\ }\href {\doibase 10.1103/23zs-8wmn} {\bibfield  {journal} {\bibinfo  {journal} {Phys. Rev. D}\ }\textbf {\bibinfo {volume} {113}},\ \bibinfo {pages} {115052} (\bibinfo {year} {2026})},\ \Eprint {http://arxiv.org/abs/2605.00103} {arXiv:2605.00103 [hep-ph]} \BibitemShut {NoStop}%
\bibitem [{\citenamefont {Angulo}\ \emph {et~al.}(2026)\citenamefont {Angulo}, \citenamefont {Arias}, \citenamefont {Bernal},\ and\ \citenamefont {Redondo}}]{Angulo:2026xjc}%
  \BibitemOpen
  \bibfield  {author} {\bibinfo {author} {\bibfnamefont {Ariel}\ \bibnamefont {Angulo}}, \bibinfo {author} {\bibfnamefont {Paola}\ \bibnamefont {Arias}}, \bibinfo {author} {\bibfnamefont {Nicol{\'a}s}\ \bibnamefont {Bernal}}, \ and\ \bibinfo {author} {\bibfnamefont {Javier}\ \bibnamefont {Redondo}},\ }\bibfield  {title} {\enquote {\bibinfo {title} {{From Rags to Jeans: Axion Miniclusters from Early Matter Domination}},}\ }\href@noop {} {\  (\bibinfo {year} {2026})},\ \Eprint {http://arxiv.org/abs/2606.19439} {arXiv:2606.19439 [hep-ph]} \BibitemShut {NoStop}%
\end{thebibliography}%
\end{document}